\documentclass[pdflatex,sn-mathphys-num]{sn-jnl}

\usepackage{graphicx}%
\usepackage{multirow}%
\usepackage{amsmath,amssymb,amsfonts}%
\usepackage{amsthm}%
\usepackage{mathrsfs}%
\usepackage[title]{appendix}%
\usepackage{xcolor}%
\usepackage{textcomp}%
\usepackage{manyfoot}%
\usepackage{booktabs}%
\usepackage{algorithm}%
\usepackage{algorithmicx}%
\usepackage{algpseudocode}%
\usepackage{listings}%
\usepackage{tcolorbox}
\usepackage{tabularx}
\tcbuselibrary{breakable}
\usepackage{tikz}
\usetikzlibrary{positioning, arrows.meta}
\usepackage{hyperref}
\usepackage{enumitem}
\usetikzlibrary{shadows}
\newcommand{\q}[1]{\textbf{#1}}
\newcommand{\core}{$\bigstar$\,}
\newcommand{\stage}[1]{\par\medskip\noindent{\small\textsc{\textbf{Stage: #1}}}\par\nopagebreak\smallskip}
\setlist[enumerate]{itemsep=0.35em, topsep=0.3em, leftmargin=2.6em}

\theoremstyle{thmstyleone}%
\theoremstyle{thmstyletwo}%

\theoremstyle{thmstylethree}%

\begin{document}

\title[Article Title]{A stage-by-stage checklist for responsible AI in weather and climate modelling}


\author*[1]{\fnm{Amirpasha} \sur{Mozaffari}}\email{amirpasha.mozaffari@bsc.es}

\author[1]{\fnm{Filippo} \sur{Dainelli}}\email{filippo.dainelli@bsc.es}

\author[1]{\fnm{Marina} \sur{Castaño}}\email{marina.castano@bsc.es}

\author[1]{\fnm{Lluís} \sur{Palma}}\email{lluis.palma@bsc.es}

\author[1]{\fnm{Alessio} \sur{Melli}}\email{alessio.melli@bsc.es}

\author[1]{\fnm{Oscar} \sur{Dimdore-Miles}}\email{oscar.dimdore@bsc.es}

\author[1,2]{\fnm{Bruna} \sur{Gràvalos Talló}}\email{brunagt03@gmail.com} 

\author[1]{\fnm{Yara} \sur{Yousef}}\email{yara.yousef@bsc.es}

\author[1]{\fnm{Amanda} \sur{Duarte}}\email{amanda.duarte@bsc.es}

\affil[1]{\orgdiv{Earth Sciences Department}, \orgname{Barcelona Supercomputing Center (BSC)}, \orgaddress{\city{Barcelona}, \country{Spain}}}

\affil[2]{\orgname{Present address: Independent Researcher}, \orgaddress{\city{Copenhagen}, \country{Denmark}}}


\abstract{As machine learning and artificial intelligence find their way into nearly every aspect of climate, weather, and Earth system modelling, it is worth analysing how our design decisions shape the science, the computational resources required, and the communities affected by our models. A growing body of literature discusses the ethical, equitable, green, transparent, and trustworthy implementation of ML/AI in Earth and environmental sciences, yet translating these principles into day-to-day research practice remains a challenge. Here, we distill these discussions into a practical checklist that ML/AI and Earth science practitioners can use to assess their own applications across three dimensions of responsible AI: environmental sustainability, equity and fairness, and trustworthiness and transparency. For each question, we point to concrete examples and actionable suggestions from recent literature, in order to bridge the gap between aspirational principles and the decisions researchers face at every stage of the model development pipeline.}




\maketitle

\section{Introduction}\label{sec1}

The rapid adoption of Machine Learning (ML) and Artificial Intelligence (AI) across scientific disciplines has been accompanied by a growing recognition that transparency and accountability must be built into the development process. To this end, ethical guidelines have been published both in private \cite{microsoft_responsible_ai,google_ai_principles} and intergovernmental bodies \cite{eu_hleg_ethics_ai_2019,unesco2021recommendation,oecd_ai_principles_2019}. In response, the broader AI community has developed practical documentation tools: \citet{mitchell2019model} introduced \textit{Model Cards} for transparent model reporting, \citet{gebru2021datasheets} proposed \textit{Datasheets for Datasets} to systematically document data collection and curation; and \citet{schwartz2020green} and \citet{strubell2019energy} drew attention to the growing carbon footprint of ML training, arguing that efficiency and energy consumption should be reported alongside accuracy. Frontier AI laboratories have further extended this tradition through \textit{system cards} covering safety and risk. Together, these efforts signal a maturing consensus that responsible AI requires structured reflection at every stage of the model lifecycle. A useful organising distinction has emerged in this context: 
\textit{green-by AI} refers to the use of AI to tackle environmental 
challenges, such as improving weather forecasts or optimising energy systems; while \textit{green-in AI} refers to making AI systems themselves more energy-efficient and environmentally sustainable \cite{boloncanedo2024greenai, schwartz2020green}. Both imperatives apply to Earth and climate sciences, where ML models are simultaneously tools for understanding the environment and consumers of the very resources that impact it. In fact, the computational demands of large geoscientific models carry a real carbon cost; models trained on historically biased or geographically uneven observation networks can propagate existing inequities in climate services; and their outputs increasingly inform decisions affecting vulnerable communities \citep{mcgovern2022we, rolnick2022tackling}. Like many scientific communities, we face the same challenge of translating a growing body of principles into day-to-day research practice \citep{madaio2020co, madaio2024tinker, gichoya2021equity}.

Several frameworks have emerged to guide this translation. The \textsc{FAIR} principles (Findable, Accessible, 
Interoperable, and Reusable) established a widely adopted standard 
for scientific data stewardship \citep{wilkinson2016fairprinciples}, 
subsequently extended through \textsc{FAIR2} and related efforts to 
address reproducibility and reusability beyond data alone \cite{barker2022introducing}. The 
\textsc{CARE} principles (Collective Benefit, Authority to Control, 
Responsibility, and Ethics) complement \textsc{FAIR} by centering 
the rights of data-sovereign communities, particularly in the Global 
South \citep{jennings2023applying}. In the Earth and environmental 
sciences, the \textsc{FATES} principles (Fairness, Accountability, 
Transparency, Ethics, and Sustainability) offer a domain-specific 
ethical compass for AI/ML applications \citep{reichstein2025early}. 
In the broader computational sciences, the \textsc{GREENER} framework (Governance, Responsibility, Estimation, Energy and embodied 
impacts, New collaborations, Education, and Research) addresses 
the environmental sustainability of computing itself 
\citep{lannelongue2023greener}, while \citet{lannelongue2023primer} 
provides practical guidance on estimating the carbon footprint of 
computational workflows. Underpinning all of these efforts is the 
UNESCO Recommendation on the Ethics of Artificial Intelligence 
\citep{unesco2021recommendation}, adopted by 193 member states in 
2021 as the first global standard-setting instrument for AI ethics, 
with explicit attention to environmental sustainability, fairness, 
and the equitable distribution of AI benefits. Yet despite this 
growing landscape of principles, translating them into day-to-day 
research decisions remains a challenge \citep{madaio2020co, 
madaio2024tinker}. Inspired by the checklist format that \citet{madaio2020co,cabitza2021need,lekadir2021future,norgeot2020minimum} co-designed with AI practitioners to operationalize ethical AI principles, we argue that a similarly practical and domain-specific framework can serve the Earth sciences community by raising the relevant questions at the point in a project when they can still be acted on, across three dimensions: environmental sustainability, equity and fairness, and trustworthiness and transparency. We propose such a checklist here. It is intended to help scientists assess their work against these principles at any point in a project -- before it starts, while it is under way, or once it is complete -- and to make the choices they make visible to others.

\begin{tcolorbox}[
  colback=blue!4!white,
  colframe=blue!40!black,
  title=\textbf{Key Takeaway},
  breakable,
]
Principles for green, equitable, and trustworthy AI in weather and climate modelling are well established, but they are rarely factored into the decisions researchers make day to day. We gather and translate them into 29 practitioner-facing questions, ordered by project stage so that each is raised while it is still cheap to act on: before training, not after.

\end{tcolorbox}

\section{Checklist}\label{sec2}

\subsection{Structure and use of the checklist}\label{sec2:use}

The checklist is a self-assessment tool for researchers and teams who develop ML/AI models for weather, climate, and Earth-system applications. It does not certify a model or set a pass mark. Its purpose is to make sure that the environmental, social, and scientific consequences of a project are considered while they can still be acted on, and that the choices made are recorded. It can be used when a new project is being scoped, during a project that is already under way, or retrospectively on completed work, as we do for two of our own studies in Section~\ref{sec3}.

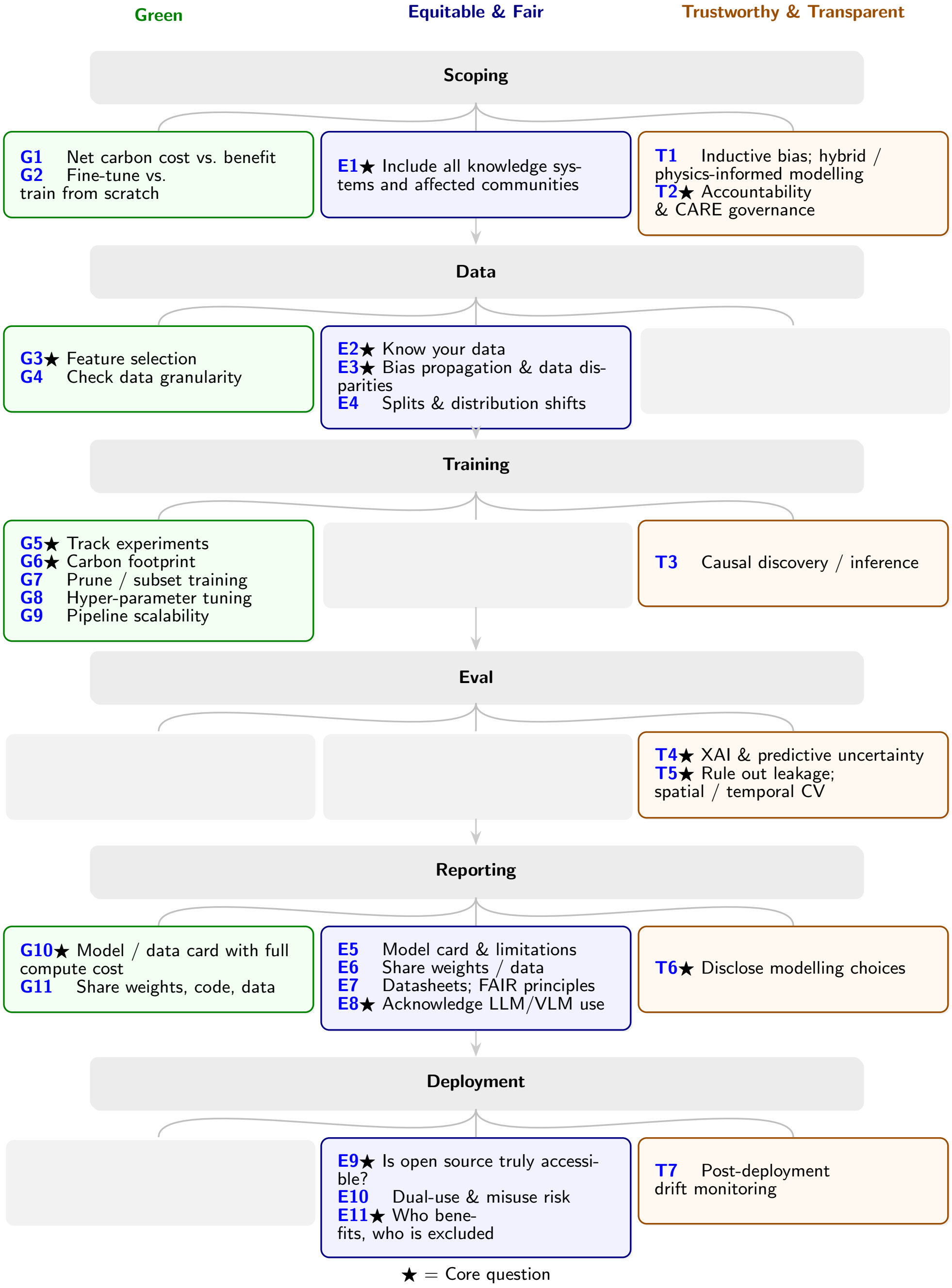
\begin{figure}[t]
    \centering
    \resizebox{\textwidth}{!}{
\begin{tikzpicture}[
  font=\sffamily,
  stage/.style={rectangle, rounded corners=4pt, draw=none,
    fill=gray!15, drop shadow={opacity=0.15, shadow xshift=1pt, shadow yshift=-1pt},
    minimum width=13.5cm, minimum height=0.9cm,
    align=center, font=\sffamily\bfseries\small},
  pill/.style={rectangle, rounded corners=4pt, thick, anchor=north,
    drop shadow={opacity=0.1, shadow xshift=1pt, shadow yshift=-1pt},
    minimum width=5.3cm, minimum height=1.5cm, align=left,
    font=\sffamily\scriptsize, text width=4.85cm, inner sep=8pt},
  gbox/.style={pill, draw=green!50!black,  fill=green!5},
  ebox/.style={pill, draw=blue!50!black,   fill=blue!5},
  tbox/.style={pill, draw=orange!60!black, fill=orange!5},
  empty/.style={pill, draw=none, fill=none, drop shadow={opacity=0}},
  arr/.style={-{Stealth[length=2.5mm]}, thick, gray!40},
  branch/.style={gray!50, thick}
]

\def\xL{-5.55} \def\xM{0} \def\xR{5.55}

\def\pitchA{3.40} \def\pitchB{3.40} \def\pitchC{3.70}
\def\pitchD{3.40} \def\pitchE{3.70}
\pgfmathsetmacro{\Ya}{0}
\pgfmathsetmacro{\Yb}{\Ya-\pitchA}
\pgfmathsetmacro{\Yc}{\Yb-\pitchB}
\pgfmathsetmacro{\Yd}{\Yc-\pitchC}
\pgfmathsetmacro{\Ye}{\Yd-\pitchD}
\pgfmathsetmacro{\Yf}{\Ye-\pitchE}
\def\rowdrop{0.95}   

\node[font=\sffamily\scriptsize, text=green!50!black,  text width=4.85cm, align=center, anchor=south] at (\xL, \Ya+0.85) {\textbf{Green}};
\node[font=\sffamily\scriptsize, text=blue!50!black,   text width=4.85cm, align=center, anchor=south] at (\xM, \Ya+0.85) {\textbf{Equitable \& Fair}};
\node[font=\sffamily\scriptsize, text=orange!60!black, text width=4.85cm, align=center, anchor=south] at (\xR, \Ya+0.85) {\textbf{Trustworthy \& Transparent}};

\node[stage] (s1) at (\xM, \Ya) {Scoping};
\node[gbox]  (g1) at (\xL, \Ya-\rowdrop) {\textbf{\ref{item:g1}}$\phantom{\bigstar}$ Net carbon cost vs.\ benefit\\ \textbf{\ref{item:g2}}$\phantom{\bigstar}$ Fine-tune vs.\ train from scratch};
\node[ebox]  (e1) at (\xM, \Ya-\rowdrop) {\textbf{\ref{item:e1}}$\bigstar$ Include all knowledge systems and affected communities};
\node[tbox]  (t1) at (\xR, \Ya-\rowdrop) {\textbf{\ref{item:t1}}$\phantom{\bigstar}$ Inductive bias; hybrid / physics-informed modelling\\ \textbf{\ref{item:t2}}$\bigstar$ Accountability \& CARE governance};

\node[stage] (s2) at (\xM, \Yb) {Data};
\node[gbox]  (g2) at (\xL, \Yb-\rowdrop) {\textbf{\ref{item:g3}}$\bigstar$ Feature selection\\ \textbf{\ref{item:g4}}$\phantom{\bigstar}$ Check data granularity};
\node[ebox]  (e2) at (\xM, \Yb-\rowdrop) {\textbf{\ref{item:e2}}$\bigstar$ Know your data\\ \textbf{\ref{item:e3}}$\bigstar$ Bias propagation \& data disparities\\ \textbf{\ref{item:e4}}$\phantom{\bigstar}$ Splits \& distribution shifts};
\node[empty] (t2) at (\xR, \Yb-\rowdrop) {};

\node[stage] (s3) at (\xM, \Yc) {Training};
\node[gbox]  (g3) at (\xL, \Yc-\rowdrop) {\textbf{\ref{item:g5}}$\bigstar$ Track experiments\\ \textbf{\ref{item:g6}}$\bigstar$ Carbon footprint\\ \textbf{\ref{item:g7}}$\phantom{\bigstar}$ Prune / subset training\\ \textbf{\ref{item:g8}}$\phantom{\bigstar}$ Hyper-parameter tuning\\ \textbf{\ref{item:g9}}$\phantom{\bigstar}$ Pipeline scalability};
\node[empty] (e3) at (\xM, \Yc-\rowdrop) {};
\node[tbox]  (t3) at (\xR, \Yc-\rowdrop) {\textbf{\ref{item:t3}}$\phantom{\bigstar}$ Causal discovery / inference};

\node[stage] (s4) at (\xM, \Yd) {Eval};
\node[empty] (g4) at (\xL, \Yd-\rowdrop) {};
\node[empty] (e4) at (\xM, \Yd-\rowdrop) {};
\node[tbox]  (t4) at (\xR, \Yd-\rowdrop) {\textbf{\ref{item:t4}}$\bigstar$ XAI \& predictive uncertainty\\ \textbf{\ref{item:t5}}$\bigstar$ Rule out leakage; spatial / temporal CV};

\node[stage] (s5) at (\xM, \Ye) {Reporting};
\node[gbox]  (g5) at (\xL, \Ye-\rowdrop) {\textbf{\ref{item:g10}}$\bigstar$ Model / data card with full compute cost\\ \textbf{\ref{item:g11}}$\phantom{\bigstar}$ Share weights, code, data};
\node[ebox]  (e5) at (\xM, \Ye-\rowdrop) {\textbf{\ref{item:e5}}$\phantom{\bigstar}$ Model card \& limitations\\ \textbf{\ref{item:e6}}$\phantom{\bigstar}$ Share weights / data\\ \textbf{\ref{item:e7}}$\phantom{\bigstar}$ Datasheets; FAIR principles\\ \textbf{\ref{item:e8}}$\bigstar$ Acknowledge LLM/VLM use};
\node[tbox]  (t5) at (\xR, \Ye-\rowdrop) {\textbf{\ref{item:t6}}$\bigstar$ Disclose modelling choices};

\node[stage] (s6) at (\xM, \Yf) {Deployment};
\node[empty] (g6) at (\xL, \Yf-\rowdrop) {};
\node[ebox]  (e6) at (\xM, \Yf-\rowdrop) {\textbf{\ref{item:e9}}$\bigstar$ Is open source truly accessible?\\ \textbf{\ref{item:e10}}$\phantom{\bigstar}$ Dual-use \& misuse risk\\ \textbf{\ref{item:e11}}$\bigstar$ Who benefits, who is excluded};
\node[tbox]  (t6) at (\xR, \Yf-\rowdrop) {\textbf{\ref{item:t7}}$\phantom{\bigstar}$ Post-deployment drift monitoring};

\foreach \i/\gg/\ee/\tt in  {s1/g1/e1/t1, s2/g2/e2/t2, s3/g3/e3/t3, s4/g4/e4/t4, s5/g5/e5/t5, s6/g6/e6/t6}{
  \draw[branch] (\i.south) to[out=-90, in=90, looseness=0.4] (\gg.north);
  \draw[branch] (\i.south) -- (\ee.north); 
  \draw[branch] (\i.south) to[out=-90, in=90, looseness=0.4] (\tt.north);
}

\draw[arr] (e1.south) -- (s2.north);
\draw[arr] (e2.south) -- (s3.north);
\draw[arr] (e3.south) -- (s4.north);
\draw[arr] (e4.south) -- (s5.north);
\draw[arr] (e5.south) -- (s6.north);

\node[font=\sffamily\scriptsize, anchor=north] at (\xM, \Yf-\rowdrop-2.15) {$\bigstar$ = Core question};

\end{tikzpicture}
    }
    \caption{\textbf{Overview of the checklist.} The 29 questions are arranged by pillar (columns: Green, Equitable \& Fair, Trustworthy \& Transparent) and by the earliest project stage at which each should be raised (rows, from Scoping to Deployment). $\bigstar$ marks the 14 core questions, which form a minimum set for projects with limited time. Empty cells indicate that no question of that pillar is first raised at that stage.}
    \label{fig:overview}
\end{figure}

The questions are organised into three pillars that mirror the values set out in the frameworks reviewed above: \textbf{Green} (environmental sustainability), \textbf{Equitable \& Fair} (data justice, accessibility, distributive impact), and \textbf{Trustworthy \& Transparent} (interpretability, robustness, and accountability). Every question is also tagged with the project \textbf{stage} at which it is most actionable. We use six stages: \textit{Scoping} (problem definition, model and architecture choice, framing of the task), \textit{Data} (collection, curation, splitting, and pre-processing), \textit{Training} (model fitting, experimentation, optimisation), \textit{Eval} (validation, ablation, benchmarking, interpretability checks), \textit{Reporting} (documentation, model and data cards, sharing of artefacts), and \textit{Deployment} (release, accessibility, downstream use, post-deployment monitoring). Several questions span more than one stage; in such cases we tag the earliest stage at which the question should be raised, since the cost of revisiting an issue grows the further downstream it is caught. Fig.~\ref{fig:overview} arranges all 29 questions by pillar and stage.

Fourteen questions, marked $\bigstar$ throughout, are designated as \textit{core}. They span all three pillars and form a minimum set for projects with limited time. 
In Sections~\ref{sec2:green}--\ref{sec2:trust}, the lead question of each item is set in bold and followed by a short explanation and key references. Extended guidance, worked examples, and further tools for each question are given in Supplementary Note~1, and metrics that can help answer the quantifiable questions are collected in Supplementary Tables~2--5.

In practice, a team works through the questions for the current project stage and records one of four answers for each in the Self-Assessment Card (Supplementary Table~1): \textit{Done}, \textit{Aware} (recognised but not yet addressed), \textit{No} (not considered), or \textit{N/A}. The \textit{Aware} option lets a team record an issue it has identified but cannot yet resolve, rather than forcing a yes-or-no answer. We recommend returning to the card at four points in a project (Section~\ref{sec4:impl}) and publishing the completed card with the work. The Quick-Reference box at the end of this section lists all questions on a single page for routine use. The remainder of this section presents the questions pillar by pillar; Section~\ref{sec3} applies the checklist to two of our own studies, and Section~\ref{sec4} discusses its implementation and limitations.

\subsection{Green}\label{sec2:green}

The environmental cost of a machine-learning project accumulates across its whole development cycle, not only in the final training run that gets reported \cite{strubell2019energy}. Most of the decisions determining that cost -- e.g.\ whether to train from scratch or fine-tune an existing model, at what resolution, and on how much data -- are made early, while they are still cheap to revisit \cite{lannelongue2023greener}. The questions below follow the order of development.

\stage{Scoping}
\begin{enumerate}[label=G\arabic*, ref=G\arabic*, series=green]
    \item \label{item:g1} \q{If my goal is to replace a numerical model with an ML/AI model (e.g.\ to reduce inference time or computational cost), have I estimated the net carbon impact of my model, and does the expected benefit justify the training and inference cost?} \cite{stern2025green,rieutford2026carbonweather}
    \item \label{item:g2} \q{Do I need to train a model from scratch, or is there an existing pretrained or foundation model that I can adapt or fine-tune instead?} \cite{zhu2026foundationsearthFM}
\end{enumerate}

\stage{Data}
\begin{enumerate}[label=G\arabic*, ref=G\arabic*, resume=green]
    \item \label{item:g3} \core\q{Do I need all the features I am training on, or only those that carry the strongest signal?} Feature selection before or during \textit{Training} reduces the dimensionality of the feature space, and with it computational time and resource use, while preserving performance \cite{guyon2003variableselection}. Ablation and sensitivity studies during \textit{Eval} confirm whether all features are needed and that performance is not dominated by one or two of them \cite{verdecchia2022datacentricgreenai}.
    \item \label{item:g4} \q{Have I assessed the data granularity my task requires (spatial resolution, spatial domain, and temporal coverage) against what is strictly necessary?} Unnecessarily detailed data adds computational cost without improving the target outcome.
\end{enumerate}

\stage{Training}
\begin{enumerate}[label=G\arabic*, ref=G\arabic*, resume=green]
    \item \label{item:g5} \core\q{Do I keep track of all my experiments?} Experiment tracking avoids accidental reruns, links each run to a specific git commit, and makes it possible to estimate the compute hours of the whole R\&D cycle rather than the final training run alone. Tools such as MLflow \cite{zaharia2018mlflow} and Weights \& Biases \cite{biewald2020wandb} support both experiment tracking and git integration.
    \item \label{item:g6} \core\q{Am I tracking the carbon footprint of all my runs -- training, hyperparameter tuning, and other experiments -- with existing open-source tools, and accounting for the carbon intensity of the computing location?} The same experiment can produce up to 30 times more CO$_2$ emissions depending on the energy grid used \cite{henderson2020systematic}; choosing the lower-carbon option requires no change to the model and has an immediate impact. Free tools such as CodeCarbon \cite{benoitcourty2026codecarbon} and the Green Algorithms calculator \cite{lannelongue2021green} estimate emissions from hardware and location; further tools for HPC and other platforms are listed in Supplementary Note~1.
    \item \label{item:g7} \q{Have I tested whether my model really requires its full capacity, or whether training on a subset of my data is sufficient?} If the model will be used for inference, would it benefit from pruning, quantisation, or distillation? For example, reworking the 3D Pangu-Weather model \cite{bi2022panguweather3dhighresolutionmodel} into a 2D transformer reduced computation by 20--30\% and model size by 40\% \cite{to2024architectural}, and training on a fraction of the available data can match or even exceed full-data performance \cite{valencia2025dataefficientensembleweatherforecasting}.
    \item \label{item:g8} \q{Did I use a hyperparameter-optimisation tool instead of trial and error?} Several frameworks designed for AI/ML tasks support automatic hyperparameter search, including Optuna \cite{akiba2019optuna} and KerasTuner \cite{omalley2019kerastuner}.
    \item \label{item:g9} \q{Have I profiled the scalability of my training and inference pipelines in terms of processor count, memory usage, and I/O performance?} Inspecting the traces of training and inference runs reveals inefficiencies early, such as underutilised processors, memory bottlenecks or I/O stalls, which translate directly into wasted energy.
\end{enumerate}

\stage{Reporting}
\begin{enumerate}[label=G\arabic*, ref=G\arabic*, resume=green]
    \item \label{item:g10} \core\q{Have I produced a model card or data card that includes energy consumption and carbon footprint, and documented the full computational cost of the project, including all experimental runs and not just the final training run?} Reporting only the final model's cost systematically underestimates the footprint of the R\&D cycle; extending model cards \cite{mitchell2019model} with these figures lets others weigh the environmental cost of reuse.
    \item \label{item:g11} \q{Have I shared model weights, training code, and pre-processed datasets where possible, to avoid redundant retraining by other groups?} \ref{item:e6} lists what a complete release should contain.
\end{enumerate}

\subsection{Equitable and Fair}\label{sec2:fair}

Ensuring equitable and fair AI means building an ethical perspective in from the planning stage, and revisiting it at each step \cite{ghamisi2024responsible}. This means incorporating diverse sources of knowledge \cite{sethy2025indigenous}, researching the dataset for biases or characteristics that need mitigating \cite{gevaert2024auditing}, and ensuring full reproducibility through open-science practices. None of this is possible without asking, at every phase, which communities are affected and how \cite{unesco2021recommendation}. The questions below follow that same logic.

\stage{Scoping}
\begin{enumerate}[label=E\arabic*, ref=E\arabic*, series=eef]
    \item \label{item:e1} \core\q{Have all knowledge systems, including impacted communities and domain experts, been considered in the problem scoping?} Does the project follow a collaborative model in which they share power and responsibility? \cite{mozaffari2026rise,mcgovern2022we} We suggest reporting how it was determined which communities are affected, which of them were included, and how.
\end{enumerate}

\stage{Data}
\begin{enumerate}[label=E\arabic*, ref=E\arabic*, resume=eef]
    \item \label{item:e2} \core\q{Have I understood the data I will use as input, including how it was created and the biases it may carry?} This includes reading Datasheets for Datasets \cite{connolly2025datasheets,gebru2021datasheets} and knowing whether the data come from observations, numerical models, or a combination of both.
    \item \label{item:e3} \core\q{Have I analysed how bias propagates through my model?} Have I inspected the data quality, coverage, and accuracy, and traced how upstream biases (sensor placement, funding priorities, historical instrument changes) affect downstream predictions? If I find disparities, can I incorporate them into my design to reduce their impact? \cite{connolly2025datasheets,mcgovern2022we,mcgovern2024identifying} We suggest reporting which biases were considered and how they were addressed.
    \item \label{item:e4} \q{Is the distribution of the data preserved across the training, validation, and test splits?} Have I evaluated how my model performs on out-of-distribution inputs arising from non-stationarity, instrument changes, and distributional shifts after deployment? Have I tested edge cases and defined physical bounds on outputs? \cite{mcgovern2022we} \ref{item:t5} covers the corresponding evaluation design.
\end{enumerate}

\stage{Reporting}
\begin{enumerate}[label=E\arabic*, ref=E\arabic*, resume=eef]
    \item \label{item:e5} \q{Am I preparing a Model Card \cite{mitchell2019model} for my model, and does it clearly state the model's limitations and intended domain of application?} \ref{item:g10} adds the energy and carbon information it should contain.
    \item \label{item:e6} \q{If my model is open source, am I providing everything needed to replicate its training and evaluation?} This includes training data, saved weights, parameters, activations, checkpoints, and environments (see also \ref{item:g11}). If the training data are not directly available, am I including the preprocessing steps needed to obtain them from an accessible source?
    \item \label{item:e7} \q{If I am producing datasets, am I preparing Datasheets for Datasets?} If they are to be open and reusable for other applications, am I following the FAIR principles? \cite{wilkinson2016fairprinciples}
    \item \label{item:e8} \core\q{If I used LLMs or VLMs in the course of my work, have I acknowledged their use?} \citet{porsdam2024guidelines} discuss how to use LLMs ethically and propose a template acknowledgement, which we reproduce in Supplementary Note~1 and use in this manuscript. We further recommend disclosing which models and versions were used and for what purposes, so that readers can judge possible biases and distinguish between studies that rely on generative and agentic AI to different extents.
\end{enumerate}

\stage{Deployment}
\begin{enumerate}[label=E\arabic*, ref=E\arabic*, resume=eef]
    \item \label{item:e9} \core\q{If the model is open source and open-weight, are the code and data actually accessible?} Are they behind a paywall, or limited to a paid API? Does running the model require specific hardware, an HPC system, internet access, or other infrastructure?
    \item \label{item:e10} \q{Could my model or its outputs be repurposed against global sustainable development?} Examples include dual use, or accelerating harmful activities such as optimising fossil fuel extraction \cite{rolnick2022tackling}.
    \item \label{item:e11} \core\q{Could the deployment of my model distribute its benefits unfairly?} Are any disadvantaged communities left out? \cite{mcgovern2022we}
\end{enumerate}

\subsection{Trustworthy and Transparent}\label{sec2:trust}

Trustworthiness is not a single property of a model but a set of commitments its developers make. \citet{stall2023ethical} distinguish four: reliability (consistent, validated results), expertise (documented authorship and qualifications), authenticity (sharing code, data, and the decisions behind them) and goodwill (identifying limitations before others have to). The questions below are ordered by project stage, and each serves at least one of these commitments.

\stage{Scoping}
\begin{enumerate}[label=T\arabic*, ref=T\arabic*, series=trust]
    \item \label{item:t1} \q{Have I identified the inductive biases my architecture encodes, and assessed whether physical knowledge can be embedded directly into the model?} Architectural assumptions such as locality, recurrence, and smoothness are rarely neutral, and networks that favour simple solutions can discard causally relevant structure in favour of simpler predictors \cite{reichstein2025early, mcgovern2022we}. Hybrid or knowledge-guided modelling embeds governing equations or conservation constraints, either architecturally or through the loss function \cite{reichstein2019deep, beucler2021enforcing}; this can reduce non-physical behaviour and improve robustness, though physical consistency alone does not guarantee forecast skill \cite{bonavita2024some}.
    \item \label{item:t2} \core\q{Have I established who is accountable when this model produces harm, and who has the authority to govern its data and outputs?} Naming accountability as a principle (the ``A'' in FATES) is not the same as following it: the question only becomes operational once specific people, roles, or institutions can be named \cite{leslie2019understanding}. The CARE principles address the governance half, recognising that data-sovereign communities -- most notably Indigenous peoples and Global South partners -- should hold meaningful authority over how data describing them is collected, used, and shared \cite{carroll2020care, jennings2023applying}. In practice: can the people most affected by a model request changes, audit its decisions, or trigger its retirement, and who answers for it when it causes harm?
\end{enumerate}

\stage{Training}
\begin{enumerate}[label=T\arabic*, ref=T\arabic*, resume=trust]
    \item \label{item:t3} \q{Where outputs are used to attribute causes or answer what-if questions, have I used causal discovery or causal inference techniques to identify the relationships between variables, rather than relying on correlation alone?} \cite{campsvalls2023causalfromdata, runge2023causalinferencetimeseries} A model can be skilful and still produce counterfactuals that are not usable. This also compounds the simplicity bias raised in \ref{item:t1}.
\end{enumerate}

\stage{Eval}
\begin{enumerate}[label=T\arabic*, ref=T\arabic*, resume=trust]
    \item \label{item:t4} \core\q{Have I made my model's outputs interpretable and its confidence quantifiable?} A point prediction on its own tells a downstream user neither why the model produced it nor how much weight to place on it. Consider interpretable model classes or XAI methods \cite{acquaviva2024ethics,dramsch2025xaifostertrust}, and quantify uncertainty through ensembling, Bayesian deep learning, or conformal prediction \cite{abdar2021uqreview}. Report both spatially and across the distribution rather than as global aggregates; miscalibration in weather and climate tends to be regionally heterogeneous \cite{olivetti2025weather} -- an equity concern directly related to \ref{item:e11} -- and global means can conceal compensating errors \cite{rackow2024robustness}.
    \item \label{item:t5} \core\q{Have I ruled out data leakage in my evaluation, and does my evaluation design actually test the conditions the model will face?} Random $k$-fold cross-validation on spatially or temporally autocorrelated data systematically overstates skill \cite{roberts2017crossvalidation, schultz2021candeep}; use blocked spatial cross-validation, time-based holdouts, or leave-one-region-out splits, and check that no preprocessing step gives the model information it would not have at inference time \cite{kapoor2023leakage}. Holding out in time is not by itself sufficient if the held-out period still resembles the training period climatologically \cite{landsberg2026forecasting}. This question is the operational counterpart of \ref{item:e4}.
\end{enumerate}

\stage{Reporting}
\begin{enumerate}[label=T\arabic*, ref=T\arabic*, resume=trust]
    \item \label{item:t6} \core\q{Have I disclosed key modelling choices -- architecture, hyperparameters, loss function, evaluation metrics -- and the reasoning behind them?} \cite{mcgovern2022we} These choices constrain what a network can learn whether or not they are reported \cite{schultz2021candeep}; disclosure makes visible the inductive biases raised in \ref{item:t1}. Metric choice in particular deserves explicit justification, as data-driven forecasts can be markedly over-smoothed in ways a headline error score will not reveal \cite{bonavita2024some}.
\end{enumerate}

\stage{Deployment}
\begin{enumerate}[label=T\arabic*, ref=T\arabic*, resume=trust]
    \item \label{item:t7} \q{Once the model is deployed or released, who monitors it for drift, and on what schedule?} Climate is non-stationary by construction (\ref{item:e4}), and drift has two sources: changes upstream of the model, as when an upgrade to the system supplying initial conditions at ECMWF required the learned model to be retuned \cite{rabier2026weather}, and changes in the climate itself, with models evaluated on recent years reproducing temperatures resembling those of 15--20 years earlier \cite{landsberg2026forecasting}. Plan, before release, for monitoring of input-distribution drift, a refresh cadence, criteria for retraining or retirement, and a clear notification path to downstream users \cite{gama2014drift}.
\end{enumerate}
\begin{tcolorbox}[
  colback=gray!5!white,
  colframe=black!75,
  title=\textbf{Quick-Reference Checklist},
  breakable,
]
\begin{minipage}[t]{0.27\textwidth}
  \textbf{\textcolor{green!50!black}{Green}}\\[0.3em]
  \small
  \textit{Scoping}\\[0.2em]
  \textbf{\ref{item:g1}} Justify net carbon cost vs.\ benefit\\[0.2em]
  \textbf{\ref{item:g2}} Fine-tune rather than train from scratch\\[0.4em]
  \textit{Data}\\[0.2em]
  \textbf{\ref{item:g3}}$\bigstar$ Feature selection and ablation\\[0.2em]
  \textbf{\ref{item:g4}} Check data granularity\\[0.4em]
  \textit{Training}\\[0.2em]
  \textbf{\ref{item:g5}}$\bigstar$ Track all experiments\\[0.2em]
  \textbf{\ref{item:g6}}$\bigstar$ Track carbon footprint\\[0.2em]
  \textbf{\ref{item:g7}} Prune, distil, or train on a subset\\[0.2em]
  \textbf{\ref{item:g8}} Hyperparameter optimisation tools\\[0.2em]
  \textbf{\ref{item:g9}} Profile pipeline scalability\\[0.4em]
  \textit{Reporting}\\[0.2em]
  \textbf{\ref{item:g10}}$\bigstar$ Model/data card with full compute cost\\[0.2em]
  \textbf{\ref{item:g11}} Share weights, code, and data\\
\end{minipage}
\hfill
\begin{minipage}[t]{0.42\textwidth}
  \textbf{\textcolor{blue!60!black}{Equitable \& Fair}}\\[0.3em]
  \small
  \textit{Scoping}\\[0.2em]
  \textbf{\ref{item:e1}}$\bigstar$ Include all knowledge systems, affected communities\\[0.4em]
  \textit{Data}\\[0.2em]
  \textbf{\ref{item:e2}}$\bigstar$ Know your data (datasheet, source, type)\\[0.2em]
  \textbf{\ref{item:e3}}$\bigstar$ Bias propagation and data disparities\\[0.2em]
  \textbf{\ref{item:e4}} Splits and distribution shifts (in training, after deployment)\\[0.4em]
  \textit{Reporting}\\[0.2em]
  \textbf{\ref{item:e5}} Prepare a Model Card with limitations\\[0.2em]
  \textbf{\ref{item:e6}} Share everything needed to replicate\\[0.2em]
  \textbf{\ref{item:e7}} Datasheets for Datasets; FAIR principles\\[0.2em]
  \textbf{\ref{item:e8}}$\bigstar$ Acknowledge LLM/VLM use\\[0.4em]
  \textit{Deployment}\\[0.2em]
  \textbf{\ref{item:e9}}$\bigstar$ Is open source truly accessible?\\[0.2em]
  \textbf{\ref{item:e10}} Assess dual-use and misuse risk\\[0.2em]
  \textbf{\ref{item:e11}}$\bigstar$ Who benefits, who is excluded?\\
\end{minipage}
\hfill
\begin{minipage}[t]{0.25\textwidth}
  \textbf{\textcolor{orange!70!black}{Trustworthy \& Transparent}}\\[0.3em]
  \small
  \textit{Scoping}\\[0.2em]
  \textbf{\ref{item:t1}} Inductive bias; hybrid/physics-informed modelling\\[0.2em]
  \textbf{\ref{item:t2}}$\bigstar$ Accountability \& CARE governance\\[0.4em]
  \textit{Training}\\[0.2em]
  \textbf{\ref{item:t3}} Causal discovery/inference\\[0.4em]
  \textit{Eval}\\[0.2em]
  \textbf{\ref{item:t4}}$\bigstar$ XAI and predictive uncertainty\\[0.2em]
  \textbf{\ref{item:t5}}$\bigstar$ Rule out leakage; test on displaced regimes\\[0.4em]
  \textit{Reporting}\\[0.2em]
  \textbf{\ref{item:t6}}$\bigstar$ Disclose key modelling choices\\[0.4em]
  \textit{Deployment}\\[0.2em]
  \textbf{\ref{item:t7}} Plan post-deployment drift monitoring\\
\end{minipage}\\[0.6em]
{\small $\bigstar$ = Core question}
\end{tcolorbox}

\section{Applying the checklist to our own work}\label{sec3}

To practise what we preach, we applied the checklist retrospectively to two of our own published studies: \citet{dainelli2026synthetic} (Study A), which generates synthetic extratropical cyclone fields with a generative adversarial network (GAN), and \citet{Palma2026-fy} (Study B), which trains a transformer-based conditional variational autoencoder (cVAE) for global seasonal climate prediction. Each study was assessed by its lead author, which took approximately five minutes per study.
To summarise each assessment, the lead authors scored the 14 core questions from 0 (not addressed) to 2 (well addressed) against the rubric in Supplementary Table~6, marking \textit{N/A} where a question did not apply; Supplementary Table~7 gives the per-question scores and an overall score on a 0--10 scale (3.6 for Study A and 4.4 for Study B).

The two studies are similar in scope, and so are their profiles. Both marked the community questions \ref{item:e1} and \ref{item:e11} as not applicable, both disclosed their modelling choices in full (\ref{item:t6}), and both leave room for improvement in all three pillars. Neither study tracked every experimental run (\ref{item:g5}) or measured its carbon footprint (\ref{item:g6}, \ref{item:g10}), and neither had named who is accountable for the model and its outputs (\ref{item:t2}). The Green gaps, at least, could have been closed at little cost by adopting tracking tools at the start of each project.

The exercise also tested the checklist itself. The authors found questions with a narrow criterion (e.g.\ whether the code is available) easier to answer than broader ones (e.g.\ whether data biases were inspected). They nonetheless found the checklist useful: it helped them identify biases in their studies and develop ideas for future work. The scoring rubric and the scores for both studies are given in Supplementary Tables~6 and~7.

\section{Discussion}\label{sec4}

A substantial body of work has outlined the environmental, ethical, and scientific risks of applying ML to weather, climate, and Earth-system problems \citep{mcgovern2022we, stall2023ethical, acquaviva2024ethics, reichstein2025early}, but leaves individual researchers to work out what its principles imply for their own projects. The checklist responds to this gap, and to the call for practical accountability mechanisms made in our companion analysis of AI and inequality in climate information \citep{mozaffari2026rise}, following the approach that \citet{madaio2020co} established for fairness in AI more broadly.

Each question carries a stage tag, from Scoping to Deployment, indicating the earliest point in a project at which it should be raised. This ordering reflects the fact that early decisions, such as whether to train from scratch (\ref{item:g2}), whose knowledge informs the problem definition (\ref{item:e1}) and who is accountable for the model (\ref{item:t2}), are both the most consequential and the cheapest to revisit. The core subset and the \textit{Aware} answer serve the same aim of keeping the checklist usable under real constraints: the first gives a minimum set for projects with limited time, and the second lets a team record issues it has recognised but cannot yet address. Where questions in different pillars address the same underlying issue, as with distribution shift in \ref{item:e4} and \ref{item:t5} or regional miscalibration in \ref{item:t4} and \ref{item:e11}, we cross-reference them so that the issue can be considered once. Although no question targets LLMs or agentic AI use specifically, the questions apply to them equally: an LLM-based workflow raises the same issues of compute cost (\ref{item:g6}), data provenance (\ref{item:e2}), and transparency (\ref{item:t6}), and \ref{item:e8} covers the acknowledgement of their use.

\subsection{Implementation in practice}\label{sec4:impl}

In most Earth-science groups, the person who builds and trains a model is a doctoral or postdoctoral researcher, who is well placed to answer the questions on data, training, and evaluation. Others, such as those on community involvement (\ref{item:e1}), accountability (\ref{item:t2}), and the distribution of benefits (\ref{item:e11}), depend on decisions made by principal investigators, project consortia, and institutions. We therefore recommend that the checklist be treated as a team document, with the principal investigator responsible for the Scoping and Deployment questions and, in larger projects, a named team member responsible for each pillar.

We suggest four points at which a team should return to the card: when the project is scoped and its proposal written, when the training data are fixed, before the main training begins, and before results are submitted or a model is released. Most projects pass these points whatever their size or funding model, and they usually coincide with an existing conversation, such as a proposal review, a supervision or group meeting, or an internal review before submission, so the checklist adds little extra cost.

Beyond individual projects, journals and conferences could request a completed card as supplementary material, as is already done for reproducibility and reporting checklists in ML and clinical AI \citep{norgeot2020minimum, kapoor2024reforms}, and HPC centres and funders could ask for the estimated and realised carbon cost of a project (\ref{item:g6}, \ref{item:g10}) in resource allocation proposals, in the same way that data management plans are now standard in grant applications. Adoption at this level would make these choices comparable across projects and give researchers a clear incentive to engage with them.

\subsection{Limitations}

Any checklist risks becoming a formality, completed to satisfy a requirement without changing the work it describes \citep{madaio2020co}; we mitigate this by recommending that the card be published with the work, where reviewers and readers can examine it. Completing the checklist also takes time, a cost that falls most heavily on small groups and early-career researchers. The stage tags and the core subset keep the effort proportionate, and several questions, such as experiment tracking (\ref{item:g5}) and leakage checks (\ref{item:t5}), describe practices that save time over the course of a project \citep{kapoor2023leakage}.

Some questions concern institutional arrangements and external partnerships that an individual researcher cannot settle. We retain these questions because recording an issue early, even as \textit{Aware}, brings it to the attention of those in a position to act. Finally, the pillars can conflict: ensemble-based uncertainty quantification (\ref{item:t4}) increases computational cost (\ref{item:g6}), open release of model weights (\ref{item:g11}) may increase the risk of misuse (\ref{item:e10}), and the openness promoted by \textsc{FAIR} can conflict with the community authority over data set out in \textsc{CARE} \citep{carroll2020care}. The checklist does not resolve such trade-offs but makes them explicit, so that the choice made in each case is documented and open to scrutiny.

\section{Conclusion}

As ML and AI become central to Earth Science research, the decisions made in developing these models shape the computational resources they consume, the fairness of the information they produce, and the confidence that users can place in their outputs. We have proposed a practical procedure for addressing these concerns: a checklist of 29 questions organised into Green, Equitable \& Fair, and Trustworthy \& Transparent pillars, tagged by project stage, together with a self-assessment card for recording progress. As ML takes on a larger role in producing the climate information on which adaptation and policy decisions depend, we regard this kind of reflection as a necessary part of research practice, and we offer the checklist as a foundation for the community to use and develop.

\backmatter

\bmhead{Supplementary information}

Supplementary Note~1 (extended guidance for each question) and Supplementary Tables~1--7 (Self-Assessment Card, metrics, and the assessment of the two example studies) accompany this article.


\section*{Declarations}

\bmhead{Funding}
AMo acknowledges the Grant JDC2023-051208-I, funded by MICIU/AEI/10.13039/501100011033 and, as appropriate, by “ERDF A way of making Europe”, by “ERDF/EU”, by the “European Union”, or by the “European Union NextGenerationEU through PRTR”. AD acknowledges an AI4S fellowship within the “Generación D” initiative by Red.es, Ministerio para la Transformación Digital y de la Función Pública, for talent attraction (C005/24-ED CV1), funded by NextGenerationEU through PRTR. This work received funding from the European Union's Horizon Europe Framework Programme through the project CONCERTO (Grant Agreement 101185000). This work, as part of TerraDT - Digital Twin of Earth System for Cryosphere, Land Surface and related interactions, has received funding from the European Union’s Horizon Europe Framework Programme (HORIZON) under Grant Agreement no. 101187992. This work was supported by the European Union’s Horizon Europe research and innovation programme under grant agreement No 101214398 (ELLIOT). This work was supported by the European Union’s Horizon Europe research and innovation programme under grant agreement No 101056933 (Climateurope2). AMo acknowledges support from the Grant PCI2024-155075-2 funded by MICIU/AEI/10.13039/501100011033 and co-funded by the European Union.
\bmhead{Competing interests}
The authors declare no competing interests.

\bmhead{Ethics approval and consent to participate}
Not applicable.

\bmhead{Consent for publication}
Not applicable.

\bmhead{Data availability}
No datasets were generated or analysed in this study. The self-assessment scores for the two studies discussed in Section~\ref{sec3} are provided in the Supplementary Information.

\bmhead{Code availability}
Not applicable. A fillable version of the Self-Assessment Card will be made available upon publication.

\bmhead{Author contributions}
AMo conceived the study; AMo, FD, MC, LP, AMe, OD, BGT, YY, and AD wrote the checklist questions; FD and LP applied the scoring to their studies; all authors reviewed and edited the manuscript.

\bmhead{Use of generative AI}

Any use of generative AI in this manuscript adheres to ethical guidelines for use and acknowledgement of generative AI in academic research \citep{porsdam2024guidelines}. Claude (Anthropic) was used to edit the manuscript and draft revisions; it was not used to design the checklist or perform any analysis. All AI-assisted text was reviewed and verified by the authors, who take full responsibility for the content.

\bibliography{sn-bibliography}

@misc{zhao2025moreunlockingspecializationtime,
title={Less is More: Unlocking Specialization of Time Series Foundation Models via Structured Pruning},
author={Lifan Zhao and Yanyan Shen and Zhaoyang Liu and Xue Wang and Jiaji Deng},
year={2025},
eprint={2505.23195},
archivePrefix={arXiv},
primaryClass={cs.LG},
url={https://arxiv.org/abs/2505.23195},
}

@article{connolly2025datasheets,
	title        = {Datasheets for Earth Science Datasets},
	author       = {Charlotte J. Connolly and Daniel M. Hueholt and Melissa A. Burt},
	year         = 2025,
	journal      = {Bulletin of the American Meteorological Society},
	publisher    = {American Meteorological Society},
	address      = {Boston MA, USA},
	volume       = 106,
	number       = 4,
	pages        = {E642 - E648},
	doi          = {10.1175/BAMS-D-24-0203.1},
	url          = {https://journals.ametsoc.org/view/journals/bams/106/4/BAMS-D-24-0203.1.xml}
}

@misc{valencia2025dataefficientensembleweatherforecasting,
title={Data-Efficient Ensemble Weather Forecasting with Diffusion Models},
author={Kevin Valencia and Ziyang Liu and Justin Cui},
year={2025},
eprint={2509.11047},
archivePrefix={arXiv},
primaryClass={cs.LG},
url={https://arxiv.org/abs/2509.11047},
}

@article{to2024architectural,
title={Architectural insights into and training methodology optimization of Pangu-Weather},
author={To, Deifilia and Quinting, Julian and Hoshyaripour, Gholam Ali and G{\"o}tz, Markus and Streit, Achim and Debus, Charlotte},
journal={Geoscientific Model Development},
volume={17},
number={23},
pages={8873--8884},
year={2024},
publisher={Copernicus Publications G{\"o}ttingen, Germany}
}

@misc{bi2022panguweather3dhighresolutionmodel,
title={Pangu-Weather: A 3D High-Resolution Model for Fast and Accurate Global Weather Forecast},
author={Kaifeng Bi and Lingxi Xie and Hengheng Zhang and Xin Chen and Xiaotao Gu and Qi Tian},
year={2022},
eprint={2211.02556},
archivePrefix={arXiv},
primaryClass={physics.ao-ph},
url={https://arxiv.org/abs/2211.02556},
}

@misc{li2026distillingtimeseriesfoundation,
title={Distilling Time Series Foundation Models for Efficient Forecasting},
author={Yuqi Li and Kuiye Ding and Chuanguang Yang and Szu-Yu Chen and Yingli Tian},
year={2026},
eprint={2601.12785},
archivePrefix={arXiv},
primaryClass={cs.LG},
url={https://arxiv.org/abs/2601.12785},
}

@misc{li2025frequencyalignedknowledgedistillationlightweight,
title={Frequency-Aligned Knowledge Distillation for Lightweight Spatiotemporal Forecasting},
author={Yuqi Li and Chuanguang Yang and Hansheng Zeng and Zeyu Dong and Zhulin An and Yongjun Xu and Yingli Tian and Hao Wu},
year={2025},
eprint={2507.02939},
archivePrefix={arXiv},
primaryClass={cs.LG},
url={https://arxiv.org/abs/2507.02939},
}

@article{rolnick2022tackling,
title={Tackling climate change with machine learning},
author={Rolnick, David and Donti, Priya L and Kaack, Lynn H and Kochanski, Kelly and Lacoste, Alexandre and Sankaran, Kris and Ross, Andrew Slavin and Milojevic-Dupont, Nikola and Jaques, Natasha and Waldman-Brown, Anna and others},
journal={ACM Computing Surveys (CSUR)},
volume={55},
number={2},
pages={1--96},
year={2022},
publisher={ACM New York, NY}
}

@article{acquaviva2024ethics,
title={Ethics in climate AI: From theory to practice},
author={Acquaviva, Viviana and Barnes, Elizabeth A and Gagne, David John and McKinley, Galen A and Thais, Savannah},
journal={PLOS Climate},
volume={3},
number={8},
pages={e0000465},
year={2024},
publisher={Public Library of Science San Francisco, CA USA}
}

@article{stern2025green,
	title        = {Green and intelligent: the role of AI in the climate transition},
	author       = {Stern, Nicholas and Romani, Mattia and Pierfederici, Roberta and Braun, Manuel and Barraclough, Daniel and Lingeswaran, Shajeeshan and Weirich-Benet, Elizabeth and Niemann, Niklas},
	year         = 2025,
	month        = {Jun},
	day          = 23,
	journal      = {npj Climate Action},
	volume       = 4,
	number       = 1,
	pages        = 56,
	doi          = {10.1038/s44168-025-00252-3},
	issn         = {2731-9814},
	url          = {https://doi.org/10.1038/s44168-025-00252-3}
}

@article{mcgovern2022we,
title={Why we need to focus on developing ethical, responsible, and trustworthy artificial intelligence approaches for environmental science},
author={McGovern, Amy and Ebert-Uphoff, Imme and Gagne II, David John and Bostrom, Ann},
journal={Environmental Data Science},
volume={1},
pages={e6},
year={2022},
publisher={Cambridge University Press}
}

@article{gebru2021datasheets,
title={Datasheets for datasets},
author={Gebru, Timnit and Morgenstern, Jamie and Vecchione, Briana and Vaughan, Jennifer Wortman and Wallach, Hanna and Iii, Hal Daum{\'e} and Crawford, Kate},
journal={Communications of the ACM},
volume={64},
number={12},
pages={86--92},
year={2021},
publisher={ACM New York, NY, USA}
}

@ARTICLE{Palma2026-fy,
  title    = "Data-driven seasonal climate predictions via variational
              inference and transformers",
  author   = "Palma, Llu{\'\i}s and Peraza, Alejandro and Civantos-Prieto,
              David and Duarte, Amanda and Materia, Stefano and Mu{\~n}oz,
              {\'A}ngel G and Pe{\~n}a-Izquierdo, Jes{\'u}s and Romero, Laia
              and Soret, Albert and Donat, Markus G",
  journal  = "Npj Clim. Atmos. Sci.",
  volume   =  9,
  number   =  1,
  pages    = "48",
  year     =  2026,
  language = "en"
}

@article{reichstein2025early,
title={Early warning of complex climate risk with integrated artificial intelligence},
author={Reichstein, Markus and Benson, Vitus and Blunk, Jan and Camps-Valls, Gustau and Creutzig, Felix and Fearnley, Carina J and Han, Boran and Kornhuber, Kai and Rahaman, Nasim and Sch{\"o}lkopf, Bernhard and others},
journal={Nature Communications},
volume={16},
number={1},
pages={2564},
year={2025},
publisher={Nature Publishing Group UK London}
}

@article{olivetti2025weather,
author = {Olivetti, Leonardo and Messori, Gabriele},
title = {Whose weather is it? A fairness framework for data-driven weather forecasting},
journal = {ESS Open Archive},
year = {2025},
month = {oct},
day = {12},
doi = {10.22541/essoar.174802937.77365288/v2},
eprinttype = {essoar},
eprint = {174802937.77365288/v2}
}

@article{stall2023ethical,
title={Ethical and responsible use of AI/ML in the earth, space, and environmental sciences},
author={Stall, Shelley and Cervone, Guido and Coward, Caroline and Cutcher-Gershenfeld, Joel and Donaldson, Thomas J and Erdmann, Chris and Hanson, R Brooks and Holm, Jeanne and King, John Leslie and Lyon, Laura and others},
journal={Authorea Preprints},
year={2023},
publisher={Authorea}
}

@article{mcgovern2024identifying,
title={Identifying and categorizing bias in AI/ML for earth sciences},
author={McGovern, Amy and Bostrom, Ann and McGraw, Marie and Chase, Randy J and Gagne, David John and Ebert-Uphoff, Imme and Musgrave, Kate D and Schumacher, Andrea},
journal={Bulletin of the American Meteorological Society},
volume={105},
number={3},
pages={E567--E583},
year={2024},
publisher={American Meteorological Society}
}

@misc{teney2025neuralredshiftrandomnetworks,
      title={Neural Redshift: Random Networks are not Random Functions}, 
      author={Damien Teney and Armand Nicolicioiu and Valentin Hartmann and Ehsan Abbasnejad},
      year={2025},
      eprint={2403.02241},
      archivePrefix={arXiv},
      primaryClass={cs.LG},
      url={https://arxiv.org/abs/2403.02241}, 
}

@misc{battaglia2018relationalinductivebiasesdeep,
      title={Relational inductive biases, deep learning, and graph networks}, 
      author={Peter W. Battaglia and Jessica B. Hamrick and Victor Bapst and Alvaro Sanchez-Gonzalez and Vinicius Zambaldi and Mateusz Malinowski and Andrea Tacchetti and David Raposo and Adam Santoro and Ryan Faulkner and Caglar Gulcehre and Francis Song and Andrew Ballard and Justin Gilmer and George Dahl and Ashish Vaswani and Kelsey Allen and Charles Nash and Victoria Langston and Chris Dyer and Nicolas Heess and Daan Wierstra and Pushmeet Kohli and Matt Botvinick and Oriol Vinyals and Yujia Li and Razvan Pascanu},
      year={2018},
      eprint={1806.01261},
      archivePrefix={arXiv},
      primaryClass={cs.LG},
      url={https://arxiv.org/abs/1806.01261}, 
}

@article{wilkinson2016fairprinciples,
    author={Wilkinson, Mark D. and Dumontier, Michel and Aalbersberg, IJsbrand Jan and Appleton, Gabrielle and Axton, Myles and Baak, Arie and Blomberg, Niklas and Boiten, Jan-Willem and da Silva Santos, Luiz Bonino and Bourne, Philip E. and Bouwman, Jildau and Brookes, Anthony J. and Clark, Tim and Crosas, Merc{\`e} and Dillo, Ingrid and Dumon, Olivier and Edmunds, Scott and Evelo, Chris T. and Finkers, Richard and Gonzalez-Beltran, Alejandra and Gray, Alasdair J.G. and Groth, Paul and Goble, Carole and Grethe, Jeffrey S. and Heringa, Jaap and 't Hoen, Peter A.C and Hooft, Rob and Kuhn, Tobias and Kok, Ruben and Kok, Joost and Lusher, Scott J. and Martone, Maryann E. and Mons, Albert and Packer, Abel L. and Persson, Bengt and Rocca-Serra, Philippe and Roos, Marco and van Schaik, Rene and Sansone, Susanna-Assunta and Schultes, Erik and Sengstag, Thierry and Slater, Ted and Strawn, George and Swertz, Morris A. and Thompson, Mark and van der Lei, Johan and van Mulligen, Erik and Velterop, Jan and Waagmeester, Andra and Wittenburg, Peter and Wolstencroft, Katherine and Zhao, Jun and Mons, Barend},
    title={The FAIR Guiding Principles for scientific data management and stewardship},
    journal={Scientific Data},
    year={2016},
    month={Mar},
    day={15},
    volume={3},
    number={1},
    pages={160018},
    issn={2052-4463},
    doi={10.1038/sdata.2016.18},
    url={https://doi.org/10.1038/sdata.2016.18}
}

@article{dramsch2025xaifostertrust,
    author={Dramsch, Jesper S{\"o}ren and Kuglitsch, Monique M. and Fern{\'a}ndez-Torres, Miguel-{\'A}ngel and Toreti, Andrea and Albayrak, Rustem Arif and Nava, Lorenzo and Ghaffarian, Saman and Cheng, Ximeng and Ma, Jackie and Samek, Wojciech and Venguswamy, Rudy and Koul, Anirudh and Muthuregunathan, Raghavan and Hrast Essenfelder, Arthur},
    title={Explainability can foster trust in artificial intelligence in geoscience},
    journal={Nature Geoscience},
    year={2025},
    month={Feb},
    day={01},
    volume={18},
    number={2},
    pages={112-114},
    issn={1752-0908},
    doi={10.1038/s41561-025-01639-x},
    url={https://doi.org/10.1038/s41561-025-01639-x}
    }

@article{campsvalls2023causalfromdata,
    title = {Discovering causal relations and equations from data},
    journal = {Physics Reports},
    volume = {1044},
    pages = {1-68},
    year = {2023},
    note = {Discovering causal relations and equations from data},
    issn = {0370-1573},
    doi = {https://doi.org/10.1016/j.physrep.2023.10.005},
    url = {https://www.sciencedirect.com/science/article/pii/S0370157323003411},
    author = {Gustau Camps-Valls and Andreas Gerhardus and Urmi Ninad and Gherardo Varando and Georg Martius and Emili Balaguer-Ballester and Ricardo Vinuesa and Emiliano Diaz and Laure Zanna and Jakob Runge}
}

@article{runge2023causalinferencetimeseries,
    author={Runge, Jakob and Gerhardus, Andreas and Varando, Gherardo and Eyring, Veronika and Camps-Valls, Gustau},
    title={Causal inference for time series},
    journal={Nature Reviews Earth {\&} Environment},
    year={2023},
    month={Jul},
    day={01},
    volume={4},
    number={7},
    pages={487-505},
    issn={2662-138X},
    doi={10.1038/s43017-023-00431-y},
    url={https://doi.org/10.1038/s43017-023-00431-y}
}

@article{zhu2026foundationsearthFM,
	title        = {On the foundations of Earth foundation models},
	author       = {Zhu, Xiao Xiang and Xiong, Zhitong and Wang, Yi and Stewart, Adam J. and Heidler, Konrad and Wang, Yuanyuan and Yuan, Zhenghang and Dujardin, Thomas and Xu, Qingsong and Shi, Yilei},
	year         = 2026,
	month        = jan,
	journal      = {Communications Earth \& Environment},
	publisher    = {Nature Publishing Group},
	volume       = 7,
	number       = 1,
	pages        = 103,
	doi          = {10.1038/s43247-025-03127-x},
	issn         = {2662-4435},
	rights       = {2026 The Author(s)},
	abstractnote = {Foundation models have enormous potential in advancing Earth sciences. However, current approaches may not be optimal, as they focus only on a few basic features of a desirable Earth foundation model. Crafting the ideal Earth foundation model, we define eleven features which would allow such a foundation model to be beneficial for any geoscientific downstream application in an environmental- and human-centric manner. We further shed light on the way forward to achieve the ideal model and to evaluate Earth foundation models. What comes after foundation models? Energy efficient adaptation, adversarial defenses, and interpretability are among the emerging directions.},
	language     = {en}
}

@inproceedings{madaio2020co,
  title={Co-designing checklists to understand organizational challenges and opportunities around fairness in AI},
  author={Madaio, Michael A and Stark, Luke and Wortman Vaughan, Jennifer and Wallach, Hanna},
  booktitle={Proceedings of the 2020 CHI conference on human factors in computing systems},
  pages={1--14},
  year={2020}
}

@article{madaio2024tinker,
  title={Tinker, tailor, configure, customize: The articulation work of contextualizing an AI fairness checklist},
  author={Madaio, Michael A and Chen, Jingya and Wallach, Hanna and Wortman Vaughan, Jennifer},
  journal={Proceedings of the ACM on Human-Computer Interaction},
  volume={8},
  number={CSCW1},
  pages={1--20},
  year={2024},
  publisher={ACM New York, NY, USA}
}

@inproceedings{mitchell2019model,
  title={Model cards for model reporting},
  author={Mitchell, Margaret and Wu, Simone and Zaldivar, Andrew and Barnes, Parker and Vasserman, Lucy and Hutchinson, Ben and Spitzer, Elena and Raji, Inioluwa Deborah and Gebru, Timnit},
  booktitle={Proceedings of the conference on fairness, accountability, and transparency},
  pages={220--229},
  year={2019}
}

@article{schwartz2020green,
  title={Green ai},
  author={Schwartz, Roy and Dodge, Jesse and Smith, Noah A and Etzioni, Oren},
  journal={Communications of the ACM},
  volume={63},
  number={12},
  pages={54--63},
  year={2020},
  publisher={ACM New York, NY, USA}
}

@inproceedings{strubell2019energy,
  title={Energy and policy considerations for deep learning in NLP},
  author={Strubell, Emma and Ganesh, Ananya and McCallum, Andrew},
  booktitle={Proceedings of the 57th annual meeting of the association for computational linguistics},
  pages={3645--3650},
  year={2019}
}

@article{porsdam2024guidelines,
  title={Guidelines for ethical use and acknowledgement of large language models in academic writing},
  author={Porsdam Mann, Sebastian and Vazirani, Anuraag A and Aboy, Mateo and Earp, Brian D and Minssen, Timo and Cohen, I Glenn and Savulescu, Julian},
  journal={Nature Machine Intelligence},
  volume={6},
  number={11},
  pages={1272--1274},
  year={2024},
  publisher={Nature Publishing Group UK London}
}

@article{bonavita2024some,
  title={On some limitations of current machine learning weather prediction models},
  author={Bonavita, Massimo},
  journal={Geophysical Research Letters},
  volume={51},
  number={12},
  pages={e2023GL107377},
  year={2024},
  publisher={Wiley Online Library}
}

@article{mozaffari2026rise,
  title={The Rise of AI in Weather and Climate Information and its Impact on Global Inequality},
  author={Mozaffari, Amirpasha and Duarte, Amanda and Teckentrup, Lina and Materia, Stefano and Charnley, Gina EC and Palma, Lluis and Serra, Eulalia Baulenas and Bojovic, Dragana and Checchia, Paula and Carreric, Aude and others},
  journal={arXiv preprint arXiv:2603.05710},
  year={2026}
}

@article{henderson2020systematic,
  title={Towards the systematic reporting of the energy and carbon 
         footprints of machine learning},
  author={Henderson, Peter and Hu, Jieru and Romoff, Joshua and 
          Brunskill, Emma and Jurafsky, Dan and Pineau, Joelle},
  journal={Journal of Machine Learning Research},
  volume={21},
  number={248},
  pages={1--43},
  year={2020}
}

@article{lannelongue2021green,
  title={Green algorithms: quantifying the carbon footprint of computation},
  author={Lannelongue, Lo{\"i}c and Grealey, Jason and Inouye, Michael},
  journal={Advanced Science},
  volume={8},
  number={12},
  pages={2100707},
  year={2021}
}

@article{lannelongue2023primer,
  title={Carbon footprint estimation for computational research},
  author={Lannelongue, Lo{\"i}c and Inouye, Michael},
  journal={Nature Reviews Methods Primers},
  volume={3},
  number={1},
  pages={9},
  year={2023}
}

@misc{anthony2020carbontracker,
  title={Carbontracker: Tracking and predicting the carbon footprint 
         of training deep learning models},
  author={Anthony, Lasse F. W. and Kanding, Benjamin and Selvan, Raghavendra},
  year={2020},
  eprint={2007.03051},
  archivePrefix={arXiv}
}

@misc{lannelongue2022hpc,
  title={Green{A}lgorithms4{HPC}},
  author={Lannelongue, Lo{\"i}c},
  year={2022},
  howpublished={\url{https://github.com/GreenAlgorithms/GreenAlgorithms4HPC}}
}

@article{lannelongue2023greener,
  title={{GREENER} principles for environmentally sustainable 
         computational science},
  author={Lannelongue, Lo{\"i}c and others},
  journal={Nature Computational Science},
  volume={3},
  pages={514--521},
  year={2023}
}

@article{boloncanedo2024greenai,
  title={A review of green artificial intelligence: 
         Towards a more sustainable future},
  author={Bol{\'o}n-Canedo, Ver{\'o}nica and 
          Mor{\'a}n-Fern{\'a}ndez, Laura and 
          Cancela, Brais and Alonso-Betanzos, Amparo},
  journal={Neurocomputing},
  volume={599},
  pages={128096},
  year={2024}
}

@article{jennings2023applying,
  title={Applying the ‘CARE Principles for Indigenous Data Governance’to ecology and biodiversity research},
  author={Jennings, Lydia and Anderson, Talia and Martinez, Andrew and Sterling, Rogena and Chavez, Dominique David and Garba, Ibrahim and Hudson, Maui and Garrison, Nanibaa’A and Carroll, Stephanie Russo},
  journal={Nature ecology \& evolution},
  volume={7},
  number={10},
  pages={1547--1551},
  year={2023},
  publisher={Nature Publishing Group UK London}
}

@techreport{unesco2021recommendation,
  title={Recommendation on the Ethics of Artificial Intelligence},
  author={{UNESCO}},
  institution={United Nations Educational, Scientific and 
               Cultural Organization},
  year={2021},
  address={Paris},
  url={https://unesdoc.unesco.org/ark:/48223/pf0000385082}
}

@article{carroll2020care,
  title={The {CARE} Principles for Indigenous Data Governance},
  author={Carroll, Stephanie Russo and Garba, Ibrahim and Figueroa-Rodr{\'i}guez, Oscar L and Holbrook, Jarita and Lovett, Raymond and Materechera, Simeon and Parsons, Mark and Raseroka, Kay and Rodriguez-Lonebear, Desi and Rowe, Robyn and Sara, Rodrigo and Walker, Jennifer D and Anderson, Jane and Hudson, Maui},
  journal={Data Science Journal},
  volume={19},
  number={1},
  pages={43},
  year={2020},
  doi={10.5334/dsj-2020-043}
}

@article{abdar2021uqreview,
  title={A review of uncertainty quantification in deep learning: Techniques, applications and challenges},
  author={Abdar, Moloud and Pourpanah, Farhad and Hussain, Sadiq and Rezazadegan, Dana and Liu, Li and Ghavamzadeh, Mohammad and Fieguth, Paul and Cao, Xiaochun and Khosravi, Abbas and Acharya, U Rajendra and others},
  journal={Information Fusion},
  volume={76},
  pages={243--297},
  year={2021},
  publisher={Elsevier},
  doi={10.1016/j.inffus.2021.05.008}
}

@article{gawlikowski2023uqsurvey,
  title={A survey of uncertainty in deep neural networks},
  author={Gawlikowski, Jakob and Tassi, Cedrique Rovile Njieutcheu and Ali, Mohsin and Lee, Jongseok and Humt, Matthias and Feng, Jianxiang and Kruspe, Anna and Triebel, Rudolph and Jung, Peter and Roscher, Ribana and Shahzad, Muhammad and Yang, Wen and Bamler, Richard and Zhu, Xiao Xiang},
  journal={Artificial Intelligence Review},
  volume={56},
  number={Suppl 1},
  pages={1513--1589},
  year={2023},
  publisher={Springer},
  doi={10.1007/s10462-023-10562-9}
}

@article{roberts2017crossvalidation,
  title={Cross-validation strategies for data with temporal, spatial, hierarchical, or phylogenetic structure},
  author={Roberts, David R and Bahn, Volker and Ciuti, Simone and Boyce, Mark S and Elith, Jane and Guillera-Arroita, Gurutzeta and Hauenstein, Severin and Lahoz-Monfort, Jos{\'e} J and Schr{\"o}der, Boris and Thuiller, Wilfried and Warton, David I and Wintle, Brendan A and Hartig, Florian and Dormann, Carsten F},
  journal={Ecography},
  volume={40},
  number={8},
  pages={913--929},
  year={2017},
  publisher={Wiley},
  doi={10.1111/ecog.02881}
}

@article{kapoor2023leakage,
  title={Leakage and the reproducibility crisis in machine-learning-based science},
  author={Kapoor, Sayash and Narayanan, Arvind},
  journal={Patterns},
  volume={4},
  number={9},
  pages={100804},
  year={2023},
  publisher={Elsevier},
  doi={10.1016/j.patter.2023.100804}
}

@article{kapoor2024reforms,
  title={{REFORMS}: Consensus-based Recommendations for Machine-Learning-Based Science},
  author={Kapoor, Sayash and Cantrell, Emily M and Peng, Kenny and Pham, Thanh Hien and Bail, Christopher A and Gundersen, Odd Erik and Hofman, Jake M and Hullman, Jessica and Lones, Michael A and Malik, Momin M and Nanayakkara, Priyanka and Poldrack, Russell A and Raji, Inioluwa Deborah and Roberts, Michael and Salganik, Matthew J and Serra-Garcia, Marta and Stewart, Brandon M and Vandewiele, Gilles and Narayanan, Arvind},
  journal={Science Advances},
  volume={10},
  number={18},
  pages={eadk3452},
  year={2024},
  doi={10.1126/sciadv.adk3452}
}

@article{gama2014drift,
  title={A survey on concept drift adaptation},
  author={Gama, Jo{\~a}o and {\v{Z}}liobait{\.e}, Indr{\.e} and Bifet, Albert and Pechenizkiy, Mykola and Bouchachia, Abdelhamid},
  journal={ACM Computing Surveys},
  volume={46},
  number={4},
  pages={1--37},
  year={2014},
  publisher={ACM},
  doi={10.1145/2523813}
}

@article{guyon2003variableselection,
    author = {Guyon, Isabelle and Elisseeff, Andr\'{e}},
    title = {An introduction to variable and feature selection},
    year = {2003},
    issue_date = {3/1/2003},
    publisher = {JMLR.org},
    volume = {3},
    number = {null},
    issn = {1532-4435},
    journal = {J. Mach. Learn. Res.},
    month = mar,
    pages = {1157–1182},
    numpages = {26}
}

@inproceedings{verdecchia2022datacentricgreenai,
  author={Verdecchia, Roberto and Cruz, Luís and Sallou, June and Lin, Michelle and Wickenden, James and Hotellier, Estelle},
  booktitle={2022 International Conference on ICT for Sustainability (ICT4S)}, 
  title={Data-Centric Green AI An Exploratory Empirical Study}, 
  year={2022},
  volume={},
  number={},
  pages={35-45},
  doi={10.1109/ICT4S55073.2022.00015}
}

@misc{akiba2019optuna,
	title        = {Optuna: A Next-generation Hyperparameter Optimization Framework},
	author       = {Takuya Akiba and Shotaro Sano and Toshihiko Yanase and Takeru Ohta and Masanori Koyama},
	year         = 2019,
	url          = {https://arxiv.org/abs/1907.10902},
	eprint       = {1907.10902},
	archiveprefix = {arXiv},
	primaryclass = {cs.LG}
}

@misc{omalley2019kerastuner,
	title        = {KerasTuner},
	author       = {O'Malley, Tom and Bursztein, Elie and Long, James and Chollet, Fran\c{c}ois and Jin, Haifeng and Invernizzi, Luca and others},
	year         = 2019,
	howpublished = {\url{https://github.com/keras-team/keras-tuner}}
}

@article{zaharia2018mlflow,
	title        = {{Accelerating the Machine Learning Lifecycle with MLflow}},
	author       = {Zaharia, Matei A. and Chen, Andrew and Davidson, Aaron and Ghodsi, Ali and Hong, Sue Ann and Konwinski, Andy and Murching, Siddharth and Nykodym, Tomas and Ogilvie, Paul and Parkhe, Mani and Xie, Fen and Zumar, Corey},
	year         = 2018,
	journal      = {IEEE Data Eng. Bull.},
	volume       = 41,
	pages        = {39--45},
	url          = {https://api.semanticscholar.org/CorpusID:83459546}
}

@misc{biewald2020wandb,
	title        = {Experiment Tracking with Weights and Biases},
	author       = {Biewald, Lukas},
	year         = 2020,
	url          = {https://www.wandb.com/},
	note         = {Software available from wandb.com}
}

@online{microsoft_responsible_ai,
  author = {{Microsoft}},
  title = {Responsible AI: Ethical policies and practices | Microsoft AI},
  year = {2026},
  url = {https://www.microsoft.com/en-us/ai/responsible-ai},
  urldate = {2026-06-15}
}

@techreport{eu_hleg_ethics_ai_2019,
  author = {{High-Level Expert Group on Artificial Intelligence}},
  title = {Ethics guidelines for trustworthy AI},
  institution = {European Commission},
  year = {2019},
  month = {apr},
  url = {https://digital-strategy.ec.europa.eu/en/library/ethics-guidelines-trustworthy-ai},
  urldate = {2026-06-15}
}

@article{gichoya2021equity,
  title={Equity in essence: a call for operationalising fairness in machine learning for healthcare},
  author={Gichoya, Judy Wawira and McCoy, Liam G and Celi, Leo Anthony and Ghassemi, Marzyeh},
  journal={BMJ health \& care informatics},
  volume={28},
  number={1},
  pages={e100289},
  year={2021}
}

@article{norgeot2020minimum,
  title={Minimum information about clinical artificial intelligence modeling: the MI-CLAIM checklist},
  author={Norgeot, Beau and Quer, Giorgio and Beaulieu-Jones, Brett K and Torkamani, Ali and Dias, Raquel and Gianfrancesco, Milena and Arnaout, Rima and Kohane, Isaac S and Saria, Suchi and Topol, Eric and others},
  journal={Nature medicine},
  volume={26},
  number={9},
  pages={1320--1324},
  year={2020},
  publisher={Nature Publishing Group US New York}
}

@article{lekadir2021future,
  title={FUTURE-AI: guiding principles and consensus recommendations for trustworthy artificial intelligence in medical imaging},
  author={Lekadir, Karim and Osuala, Richard and Gallin, Catherine and Lazrak, Noussair and Kushibar, Kaisar and Tsakou, Gianna and Auss{\'o}, Susanna and Alberich, Leonor Cerd{\'a} and Marias, Kostas and Tsiknakis, Manolis and others},
  journal={arXiv preprint arXiv:2109.09658},
  year={2021}
}

@misc{cabitza2021need,
  title={The need to separate the wheat from the chaff in medical informatics: Introducing a comprehensive checklist for the (self)-assessment of medical AI studies},
  author={Cabitza, Federico and Campagner, Andrea},
  journal={International Journal of Medical Informatics},
  volume={153},
  pages={104510},
  year={2021},
  publisher={Elsevier}
}

@misc{oecd_ai_principles_2019,
  author       = {{OECD}},
  title        = {Recommendation of the Council on Artificial Intelligence},
  year         = {2019},
  howpublished = {OECD/LEGAL/0449},
  url          = {https://legalinstruments.oecd.org/en/instruments/OECD-LEGAL-0449}
}

@misc{google_ai_principles,
  author       = {{Google}},
  title        = {Artificial Intelligence at {Google}: Our Principles},
  year         = {2018},
  url          = {https://ai.google/principles/},
  note         = {Accessed: 2026-10-13}
}

@article{barker2022introducing,
  title={Introducing the FAIR Principles for research software},
  author={Barker, Michelle and Chue Hong, Neil P and Katz, Daniel S and Lamprecht, Anna-Lena and Martinez-Ortiz, Carlos and Psomopoulos, Fotis and Harrow, Jennifer and Castro, Leyla Jael and Gruenpeter, Morane and Martinez, Paula Andrea and others},
  journal={Scientific data},
  volume={9},
  number={1},
  pages={622},
  year={2022},
  publisher={Nature Publishing Group UK London}
}

@article{rieutford2026carbonweather,
    author = {Rieutord, Thomas and Mignon, Clément and McAufield, Ewa and Gleeson, Emily},
    title = {Energy and carbon footprint considerations for data-driven weather forecasting models},
    journal = {Weather},
    volume = {81},
    number = {4},
    pages = {114-119},
    doi = {https://doi.org/10.1002/wea.70035},
    url = {https://rmets.onlinelibrary.wiley.com/doi/abs/10.1002/wea.70035},
    eprint = {https://rmets.onlinelibrary.wiley.com/doi/pdf/10.1002/wea.70035},
    year = {2026}
}

@article{ghamisi2024responsible,
  title={Responsible AI for earth observation},
  author={Ghamisi, Pedram and Yu, Weikang and Marinoni, Andrea and Gevaert, Caroline M and Persello, Claudio and Selvakumaran, Sivasakthy and Girotto, Manuela and Horton, Benjamin P and Rufin, Philippe and Hostert, Patrick and others},
  journal={arXiv preprint arXiv:2405.20868},
  year={2024}
}

@article{gevaert2024auditing,
  title={Auditing geospatial datasets for biases: Using global building datasets for disaster risk management},
  author={Gevaert, Caroline M and Buunk, Thomas and Van Den Homberg, Marc JC},
  journal={IEEE Journal of Selected Topics in Applied Earth Observations and Remote Sensing},
  volume={17},
  pages={12579--12590},
  year={2024},
  publisher={IEEE}
}

@article{reichstein2019deep,
  title   = {Deep learning and process understanding for data-driven {Earth} system science},
  author  = {Reichstein, Markus and Camps-Valls, Gustau and Stevens, Bjorn and
             Jung, Martin and Denzler, Joachim and Carvalhais, Nuno and Prabhat},
  journal = {Nature},
  volume  = {566},
  number  = {7743},
  pages   = {195--204},
  year    = {2019},
  doi     = {10.1038/s41586-019-0912-1}
}

@book{karpatne2022knowledge,
  title     = {Knowledge Guided Machine Learning: Accelerating Discovery using
               Scientific Knowledge and Data},
  editor    = {Karpatne, Anuj and Kannan, Ramakrishnan and Kumar, Vipin},
  publisher = {Chapman and Hall/CRC},
  address   = {Boca Raton, FL},
  series    = {Chapman \& Hall/CRC Data Mining and Knowledge Discovery Series},
  year      = {2022},
  isbn      = {9780367698201},
  doi       = {10.1201/9781003143376}
}

@article{karniadakis2021physics,
  title   = {Physics-informed machine learning},
  author  = {Karniadakis, George Em and Kevrekidis, Ioannis G. and Lu, Lu and
             Perdikaris, Paris and Wang, Sifan and Yang, Liu},
  journal = {Nature Reviews Physics},
  volume  = {3},
  number  = {6},
  pages   = {422--440},
  year    = {2021},
  doi     = {10.1038/s42254-021-00314-5}
}

@article{beucler2021enforcing,
  title   = {Enforcing analytic constraints in neural networks emulating physical systems},
  author  = {Beucler, Tom and Pritchard, Michael and Rasp, Stephan and
             Ott, Jordan and Baldi, Pierre and Gentine, Pierre},
  journal = {Physical Review Letters},
  volume  = {126},
  number  = {9},
  pages   = {098302},
  year    = {2021},
  doi     = {10.1103/PhysRevLett.126.098302}
}

@article{kashinath2021physics,
  title   = {Physics-informed machine learning: case studies for weather and
             climate modelling},
  author  = {Kashinath, Karthik and Mustafa, M. and Albert, A. and Wu, J.-L. and
             Jiang, C. and Esmaeilzadeh, S. and Azizzadenesheli, K. and Wang, R. and
             Chattopadhyay, A. and Singh, A. and Manepalli, A. and Chirila, D. and
             Yu, R. and Walters, R. and White, B. and Xiao, H. and Tchelepi, H. A. and
             Marcus, P. and Anandkumar, A. and Hassanzadeh, P. and Prabhat},
  journal = {Philosophical Transactions of the Royal Society A},
  volume  = {379},
  number  = {2194},
  pages   = {20200093},
  year    = {2021},
  doi     = {10.1098/rsta.2020.0093}
}

@article{willard2022integrating,
  title   = {Integrating scientific knowledge with machine learning for
             engineering and environmental systems},
  author  = {Willard, Jared and Jia, Xiaowei and Xu, Shaoming and
             Steinbach, Michael and Kumar, Vipin},
  journal = {ACM Computing Surveys},
  volume  = {55},
  number  = {4},
  pages   = {1--37},
  articleno = {66},
  year    = {2022},
  doi     = {10.1145/3514228}
}

@misc{wing2018fates,
  author       = {Wing, Jeannette M.},
  title        = {Data for Good: {FATES}, Elaborated},
  howpublished = {Data Science Institute, Columbia University},
  year         = {2018},
  note         = {\url{https://datascience.columbia.edu/news/2018/data-for-good-fates-elaborated/},
                  accessed 2026-07-29}
}

@techreport{leslie2019understanding,
  author      = {Leslie, David},
  title       = {Understanding Artificial Intelligence Ethics and Safety: A Guide for
                 the Responsible Design and Implementation of {AI} Systems in the
                 Public Sector},
  institution = {The Alan Turing Institute},
  year        = {2019},
  eprinttype  = {arXiv},
  eprint      = {1906.05684},
  url         = {https://arxiv.org/abs/1906.05684}
}

@article{rabier2026weather,
  author  = {Rabier, Florence and Brown, Andrew and Chantry, Matthew and
             Pappenberger, Florian},
  title   = {Weather forecasting in a changing climate: the rise of {AI} and
             Machine learning?},
  journal = {Journal of the European Meteorological Society},
  volume  = {4},
  pages   = {100040},
  year    = {2026},
  doi     = {10.1016/j.jemets.2026.100040}
}

@article{landsberg2026forecasting,
  author  = {Landsberg, Jacob B. and Barnes, Elizabeth A.},
  title   = {Forecasting the Future With Yesterday's Climate: Temperature Bias in
             {AI} Weather and Climate Models},
  journal = {Geophysical Research Letters},
  volume  = {53},
  number  = {6},
  pages   = {e2025GL119740},
  year    = {2026},
  doi     = {10.1029/2025GL119740}
}

@misc{rackow2024robustness,
  author = {Rackow, Thomas and Koldunov, Nikolay and Lessig, Christian and
            Sandu, Irina and Alexe, Mihai and Chantry, Matthew and Clare, Mariana and
            Dramsch, Jesper and Pappenberger, Florian and Pedruzo-Bagazgoitia, Xabier
            and Tietsche, Steffen and Jung, Thomas},
  title  = {Robustness of {AI}-based weather forecasts in a changing climate},
  year   = {2024},
  eprint = {2409.18529},
  eprinttype = {arXiv},
  url    = {https://arxiv.org/abs/2409.18529}
}

@article{schultz2021candeep,
  author  = {Schultz, M. G. and Betancourt, C. and Gong, B. and Kleinert, F. and
             Langguth, M. and Leufen, L. H. and Mozaffari, A. and Stadtler, S.},
  title   = {Can deep learning beat numerical weather prediction?},
  journal = {Philosophical Transactions of the Royal Society A},
  volume  = {379},
  number  = {2194},
  pages   = {20200097},
  year    = {2021},
  doi     = {10.1098/rsta.2020.0097}
}

@article{mozaffari2022hpc,
  author  = {Mozaffari, Amirpasha and Langguth, Michael and Gong, Bing and
             Ahring, Jessica and Rojas Campos, Adrian and Nieters, Pascal and
             Campos Escobar, Otoniel Jos{\'e} and Wittenbrink, Martin and
             Baumann, Peter and Schultz, Martin G.},
  title   = {{HPC}-oriented Canonical Workflows for Machine Learning Applications
             in Climate and Weather Prediction},
  journal = {Data Intelligence},
  volume  = {4},
  number  = {2},
  pages   = {271--285},
  year    = {2022},
  doi     = {10.1162/dint_a_00131}
}

@article{sethy2025indigenous,
  title={Indigenous Knowledge Systems and Artificial Intelligence: towards Epistemic Justic and Inclusive Innovation},
  author={Sethy, Mayadhar},
  journal={SAARC Journal of Social Science},
  volume={3},
  number={2},
  pages={113--128},
  year={2025}
}

@misc{benoitcourty2026codecarbon,
    title        = {mlco2/codecarbon: v3.3.1},
    author       = {Benoît Courty and Victor Schmidt and Goyal-Kamal and inimaz and MarionCoutarel and Luis Blanche and Boris Feld and Amine Saboni and Jérémy Lecourt and David Berenstein and LiamConnell and Patrick LLORET and SabAmine and supatomic and Mathilde Léval and cianc and Alexis Cruveiller and Jerry Laruba Festus and Christian Bauer and Franklin Zhao and ouminasara and Aditya Joshi and Alexis Bogroff and Hugues de Lavoreille and Niko Laskaris and Alexandre Phiev and Edoardo Abati and rosekelly6400},
    year         = 2026,
    month        = sep,
    howpublished = {Zenodo, software, v3.3.1},
    doi          = {10.5281/zenodo.22676004},
}

@article{liu2025geodiversity,
  title   = {Operationalizing Geographic Diversity for the Evaluation of {AI}-Generated Content},
  author  = {Liu, Zilong and Janowicz, Krzysztof and Majic, Ivan and Mai, Gengchen and Currier, Kitty and Shi, Meilin and Fortacz, Alexandra and Karimi, Mina},
  journal = {Transactions in {GIS}},
  volume  = {29},
  pages   = {e70057},
  year    = {2025},
  doi     = {10.1111/tgis.70057}
}

@article{lequy2022fairdatasets,
  title   = {A survey on datasets for fairness-aware machine learning},
  author  = {Le Quy, Tai and Roy, Arjun and Iosifidis, Vasileios and Zhang, Wenbin and Ntoutsi, Eirini},
  journal = {{WIREs} Data Mining and Knowledge Discovery},
  volume  = {12},
  pages   = {e1452},
  year    = {2022},
  doi     = {10.1002/widm.1452}
}

@article{mehrabi2021biassurvey,
  title   = {A Survey on Bias and Fairness in Machine Learning},
  author  = {Mehrabi, Ninareh and Morstatter, Fred and Saxena, Nripsuta and Lerman, Kristina and Galstyan, Aram},
  journal = {ACM Computing Surveys},
  volume  = {54},
  number  = {6},
  articleno = {115},
  pages   = {1--35},
  year    = {2021},
  doi     = {10.1145/3457607}
}

@article{weerts2023fairlearn,
  title   = {Fairlearn: Assessing and Improving Fairness of {AI} Systems},
  author  = {Weerts, Hilde and Dud{\'i}k, Miroslav and Edgar, Richard and Jalali, Adrin and Lutz, Roman and Madaio, Michael},
  journal = {Journal of Machine Learning Research},
  volume  = {24},
  pages   = {1--8},
  year    = {2023},
  url     = {https://jmlr.org/papers/v24/23-0389.html}
}

@article{mitchell2021fairness,
  title   = {Algorithmic Fairness: Choices, Assumptions, and Definitions},
  author  = {Mitchell, Shira and Potash, Eric and Barocas, Solon and D'Amour, Alexander and Lum, Kristian},
  journal = {Annual Review of Statistics and Its Application},
  volume  = {8},
  pages   = {141--163},
  year    = {2021},
  doi     = {10.1146/annurev-statistics-042720-125902}
}

@inproceedings{gardner2019abroca,
  title     = {Evaluating the Fairness of Predictive Student Models Through Slicing Analysis},
  author    = {Gardner, Josh and Brooks, Christopher and Baker, Ryan},
  booktitle = {Proceedings of the 9th International Conference on Learning Analytics \& Knowledge ({LAK19})},
  address   = {Tempe, AZ, USA},
  publisher = {ACM},
  year      = {2019},
  doi       = {10.1145/3303772.3303791}
}

@article{vissio2020wasserstein,
  title   = {Evaluating the Performance of Climate Models Based on {W}asserstein Distance},
  author  = {Vissio, Gabriele and Lembo, Valerio and Lucarini, Valerio and Ghil, Michael},
  journal = {Geophysical Research Letters},
  volume  = {47},
  pages   = {e2020GL089385},
  year    = {2020},
  doi     = {10.1029/2020GL089385}
}

@misc{humblot2023beyondauroc,
  title         = {Beyond {AUROC} \& co. for evaluating out-of-distribution detection performance},
  author        = {Humblot-Renaux, Galadrielle and Escalera, Sergio and Moeslund, Thomas B.},
  year          = {2023},
  eprint        = {2306.14658},
  archivePrefix = {arXiv},
  primaryClass  = {cs.CV},
  url           = {https://arxiv.org/abs/2306.14658}
}

@article{yang2024oodsurvey,
  title   = {Generalized Out-of-Distribution Detection: A Survey},
  author  = {Yang, Jingkang and Zhou, Kaiyang and Li, Yixuan and Liu, Ziwei},
  journal = {International Journal of Computer Vision},
  volume  = {132},
  pages   = {5635--5662},
  year    = {2024},
  doi     = {10.1007/s11263-024-02117-4}
}

@inproceedings{chattopadhyay2020spatial,
  title     = {Deep spatial transformers for autoregressive data-driven forecasting of geophysical turbulence},
  author    = {Chattopadhyay, Ashesh and Mustafa, Mustafa and Hassanzadeh, Pedram and Kashinath, Karthik},
  booktitle = {Proceedings of the 10th International Conference on Climate Informatics ({CI2020})},
  publisher = {ACM},
  address   = {New York, NY, USA},
  year      = {2020},
  doi       = {10.1145/3429309.3429325}
}

@article{runge2019detecting,
  title   = {Detecting and quantifying causal associations in large nonlinear time series datasets},
  author  = {Runge, Jakob and Nowack, Peer and Kretschmer, Marlene and Flaxman, Seth and Sejdinovic, Dino},
  journal = {Science Advances},
  volume  = {5},
  pages   = {eaau4996},
  year    = {2019},
  doi     = {10.1126/sciadv.aau4996}
}

@article{nowack2020causal,
  title   = {Causal networks for climate model evaluation and constrained projections},
  author  = {Nowack, Peer and Runge, Jakob and Eyring, Veronika and Haigh, Joanna D.},
  journal = {Nature Communications},
  volume  = {11},
  pages   = {1415},
  year    = {2020},
  doi     = {10.1038/s41467-020-15195-y}
}

@article{gneiting2007proper,
  title   = {Strictly Proper Scoring Rules, Prediction, and Estimation},
  author  = {Gneiting, Tilmann and Raftery, Adrian E.},
  journal = {Journal of the American Statistical Association},
  volume  = {102},
  number  = {477},
  pages   = {359--378},
  year    = {2007},
  doi     = {10.1198/016214506000001437}
}

@article{levi2022regressioncalib,
  title   = {Evaluating and Calibrating Uncertainty Prediction in Regression Tasks},
  author  = {Levi, Dan and Gispan, Liran and Giladi, Niv and Fetaya, Ethan},
  journal = {Sensors},
  volume  = {22},
  number  = {15},
  pages   = {5540},
  year    = {2022},
  doi     = {10.3390/s22155540}
}

@misc{wang2025calibration,
  title         = {Calibration in Deep Learning: A Survey of the State-of-the-Art},
  author        = {Wang, Cheng},
  year          = {2025},
  eprint        = {2308.01222},
  archivePrefix = {arXiv},
  primaryClass  = {cs.LG},
  note          = {Version 4},
  url           = {https://arxiv.org/abs/2308.01222}
}

@article{brier1950verification,
  title   = {Verification of forecasts expressed in terms of probability},
  author  = {Brier, Glenn W.},
  journal = {Monthly Weather Review},
  volume  = {78},
  number  = {1},
  pages   = {1--3},
  year    = {1950},
  doi     = {10.1175/1520-0493(1950)078<0001:VOFEIT>2.0.CO;2}
}

@inproceedings{bhatt2020evaluating,
  title         = {Evaluating and Aggregating Feature-based Model Explanations},
  author        = {Bhatt, Umang and Weller, Adrian and Moura, Jos{\'e} M. F.},
  booktitle     = {Proceedings of the Twenty-Ninth International Joint Conference on Artificial Intelligence ({IJCAI-20})},
  year          = {2020},
  eprint        = {2005.00631},
  archivePrefix = {arXiv}
}

@article{torned2023greenmlreview,
  title   = {Towards Green Automated Machine Learning: Status Quo and Future Directions},
  author  = {Tornede, Tanja and Tornede, Alexander and Hanselle, Jonas and Wever, Marcel and Mohr, Felix and H{\"u}llermeier, Eyke},
  journal = {Journal of Artificial Intelligence Research},
  volume  = {77},
  pages   = {427--457},
  year    = {2023},
  doi     = {10.1613/jair.1.14340}
}

@article{budenny2022eco2AI,
  title   = {{eco2AI}: Carbon Emissions Tracking of Machine Learning Models as the First Step Towards Sustainable {AI}},
  author  = {Budennyy, S. A. and Lazarev, V. D. and Zakharenko, N. N. and Korovin, A. N. and Plosskaya, O. A. and Dimitrov, D. V. and Akhripkin, V. S. and Pavlov, I. V. and Oseledets, I. V. and Barsola, I. S. and Egorov, I. V. and Kosterina, A. A. and Zhukov, L. E.},
  journal = {Doklady Mathematics},
  volume  = {106},
  number  = {1},
  pages   = {S118--S128},
  year    = {2022},
  doi     = {10.1134/S1064562422060230}
}

@misc{wu2022sustainableai,
  title         = {Sustainable {AI}: Environmental Implications, Challenges and Opportunities},
  author        = {Wu, Carole-Jean and Raghavendra, Ramya and Gupta, Udit and Acun, Bilge and Ardalani, Newsha and Maeng, Kiwan and Chang, Gloria and Behram, Fiona Aga and Huang, James and Bai, Charles and Gschwind, Michael and Gupta, Anurag and Ott, Myle and Melnikov, Anastasia and Candido, Salvatore and Brooks, David and Chauhan, Geeta and Lee, Benjamin and Lee, Hsien-Hsin S. and Akyildiz, Bugra and Balandat, Maximilian and Spisak, Joe and Jain, Ravi and Rabbat, Mike and Hazelwood, Kim},
  year          = {2022},
  eprint        = {2111.00364},
  archivePrefix = {arXiv},
  doi           = {10.48550/arXiv.2111.00364}
}

@misc{lacoste2019carbonemissions,
  title         = {Quantifying the Carbon Emissions of Machine Learning},
  author        = {Lacoste, Alexandre and Luccioni, Alexandra and Schmidt, Victor and Dandres, Thomas},
  year          = {2019},
  eprint        = {1910.09700},
  archivePrefix = {arXiv},
  doi           = {10.48550/arXiv.1910.09700}
}

@inproceedings{bannour2021carbonnlp,
  title     = {Evaluating the carbon footprint of {NLP} methods: a survey and analysis of existing tools},
  author    = {Bannour, Nesrine and Ghannay, Sahar and N{\'e}v{\'e}ol, Aur{\'e}lie and Ligozat, Anne-Laure},
  booktitle = {Proceedings of the Second Workshop on Simple and Efficient Natural Language Processing},
  publisher = {Association for Computational Linguistics},
  address   = {Virtual},
  pages     = {11--21},
  year      = {2021},
  doi       = {10.18653/v1/2021.sustainlp-1.2}
}

@article{peykani2026greenaireview,
  title   = {Green Artificial Intelligence: A Comprehensive Review of Metrics, Tools, Challenges, Trends, and Future Prospects},
  author  = {Peykani, Pejman and Emrouznejad, Ali and Ghanidel, Sanly and Javadi-Sisi, Iman and Mirjalili, Seyedali},
  journal = {Archives of Computational Methods in Engineering},
  year    = {2026},
  doi     = {10.1007/s11831-026-10546-2}
}

@article{geirhos2020shortcut,
  title   = {Shortcut learning in deep neural networks},
  author  = {Geirhos, Robert and Jacobsen, J{\"o}rn-Henrik and Michaelis, Claudio and Zemel, Richard and Brendel, Wieland and Bethge, Matthias and Wichmann, Felix A.},
  journal = {Nature Machine Intelligence},
  volume  = {2},
  number  = {11},
  pages   = {665--673},
  year    = {2020},
  doi     = {10.1038/s42256-020-00257-z}
}

@article{dainelli2026synthetic,
      author = "Filippo Dainelli and Riccardo Taormina and Guido Ascenso and Enrico Scoccimarro and Matteo Giuliani and Andrea Castelletti",
      title = "Synthetic Generation of Extratropical Cyclones’ Fields with Generative Adversarial Networks",
      journal = "Artificial Intelligence for the Earth Systems",
      year = "2026",
      publisher = "American Meteorological Society",
      address = "Boston MA, USA",
      volume = "5",
      number = "2",
      doi = "10.1175/AIES-D-25-0005.1",
      pages=      "250005",
      url = "https://journals.ametsoc.org/view/journals/aies/5/2/AIES-D-25-0005.1.xml"
}

\end{document}


\title[Supplementary Information]{Supplementary Information for: A stage-by-stage checklist for responsible AI in weather and climate modelling}


\author*[1]{\fnm{Amirpasha} \sur{Mozaffari}}\email{amirpasha.mozaffari@bsc.es}

\author[1]{\fnm{Filippo} \sur{Dainelli}}\email{filippo.dainelli@bsc.es}

\author[1]{\fnm{Marina} \sur{Castaño}}\email{marina.castano@bsc.es}

\author[1]{\fnm{Lluís} \sur{Palma}}\email{lluis.palma@bsc.es}

\author[1]{\fnm{Alessio} \sur{Melli}}\email{alessio.melli@bsc.es}

\author[1]{\fnm{Oscar} \sur{Dimdore-Miles}}\email{oscar.dimdore@bsc.es}

\author[1,2]{\fnm{Bruna} \sur{Gràvalos Talló}}\email{brunagt03@gmail.com} 

\author[1]{\fnm{Yara} \sur{Yousef}}\email{yara.yousef@bsc.es}

\author[1]{\fnm{Amanda} \sur{Duarte}}\email{amanda.duarte@bsc.es}

\affil[1]{\orgdiv{Earth Sciences Department}, \orgname{Barcelona Supercomputing Center (BSC)}, \orgaddress{\city{Barcelona}, \country{Spain}}}

\affil[2]{\orgname{Present address: Independent Researcher}, \orgaddress{\city{Copenhagen}, \country{Denmark}}}

\maketitle

\section*{Supplementary Note 1: Extended guidance per question}

This note gives the full guidance, worked examples, and additional tools for each question of the checklist. Question IDs match those in the main text, and $\bigstar$ marks the 14 core questions.

\subsection*{Green}

\textit{Scoping.}
\begin{enumerate}[label=G\arabic*, ref=G\arabic*, series=green]
    \item \label{si:G1} If my goal is to replace a numerical model with an ML/AI model (e.g.\ to reduce inference time or computational cost), have I estimated the net carbon impact of my model, and does the expected benefit justify the training and inference cost? \cite{stern2025green,rieutford2026carbonweather}
    \item \label{si:G2} Do I need to train a model from scratch, or is there an existing pretrained or foundation model that I can adapt or fine-tune instead? \cite{zhu2026foundationsearthFM}
\end{enumerate}

\textit{Data.}
\begin{enumerate}[label=G\arabic*, ref=G\arabic*, resume=green]
    \item \label{si:G3} $\bigstar$\,Do I need all the features I am training on, or only those that carry the strongest signal? Before or during \textit{Training}, feature selection algorithms can help reduce the dimensionality of the feature space, reducing computational time and resource usage while preserving performance \cite{guyon2003variableselection}. During \textit{Eval}, ablation studies and sensitivity analyses can be used to confirm whether all features are truly necessary, and additionally help assess the robustness of the model by verifying that its performance is not dominated by only one or two features \cite{verdecchia2022datacentricgreenai}.
    \item \label{si:G4} Have I assessed the data granularity my task requires (spatial resolution, spatial domain, and temporal coverage) against what is strictly necessary? Once the project scope has been defined, working with unnecessarily detailed data adds computational cost without improving the target outcome.
\end{enumerate}

\textit{Training.}
\begin{enumerate}[label=G\arabic*, ref=G\arabic*, resume=green]
    \item \label{si:G5} $\bigstar$\,Do I keep track of all my experiments? Using experiment tracking tools helps with making informed decisions on training runs, avoiding accidental reruns, and estimating the compute hours for the whole R\&D cycle rather than the final training run alone. Tracking is also key for traceability; experiments are linked to specific git commits preventing redundant runs caused by lost or untracked changes. Tools such as MLflow \cite{zaharia2018mlflow} and Weights \& Biases \cite{biewald2020wandb} support both experiment tracking and git integration. Workflow frameworks go further, giving each run a persistent identifier and machine-readable record of its environment and parameters, thus preserving unsuccessful runs along with the publishable ones \cite{mozaffari2022hpc}.
    \item \label{si:G6} $\bigstar$\,Am I tracking the carbon footprint of all my runs -- training, hyperparameter tuning, and other experiments -- with existing open-source tools, and accounting for the carbon intensity of the computing location? The same experiment can produce up to 30 times more CO$_2$ emissions depending on the energy grid used \cite{henderson2020systematic}; choosing the lower-carbon option requires no change to the model and has an immediate impact. Several free tools are available: CodeCarbon (\texttt{https://codecarbon.io}) \cite{benoitcourty2026codecarbon} integrates directly into Python pipelines and estimates emissions based on hardware and location; CarbonTracker \cite{anthony2020carbontracker} similarly tracks and predicts the carbon footprint of deep learning training runs; the Green Algorithms calculator (\texttt{www.green-algorithms.org}) \cite{lannelongue2021green} supports a broader range of hardware and computing platforms beyond GPU/Python workflows, also offering location-aware estimates; GreenAlgorithms4HPC \cite{lannelongue2022hpc} is specifically designed for High Performance Computing (HPC) environments; and \citet{lannelongue2023primer} provides practical guidance on choosing the right estimation approach for a given setup. The Electricity Maps interactive tool (\texttt{https://app.electricitymaps.com/map}) provides a free real-time view of carbon intensity by country and region.
    \item \label{si:G7} Have I tested whether my model really requires its full capacity, or whether training on a subset of my data is sufficient? If the model will be used for inference, would it benefit from pruning, quantisation, or distillation? \cite{li2025frequencyalignedknowledgedistillationlightweight,zhao2025moreunlockingspecializationtime,li2026distillingtimeseriesfoundation} For example, the original 3D Pangu-Weather model \cite{bi2022panguweather3dhighresolutionmodel} was later modified by another group into a 2D transformer, yielding a 20--30\% reduction in computation; replacing its positional bias with a relative bias reduced model size by 40\%, and a revised training procedure led to 30\% faster convergence without any further tuning \cite{to2024architectural}. Similarly, other studies show that training on a fraction of the available data not only yields similar performance but in some cases exceeds that of models trained on the full dataset \cite{valencia2025dataefficientensembleweatherforecasting}.
    \item \label{si:G8} Did I use a hyperparameter-optimisation tool instead of trial and error? Several frameworks designed for AI/ML tasks support automatic hyperparameter search, including Optuna \cite{akiba2019optuna} and KerasTuner \cite{omalley2019kerastuner}.
    \item \label{si:G9} Have I profiled the scalability of my training and inference pipelines in terms of processor count, memory usage, and I/O performance? Understanding how my model scales with available hardware and inspecting the traces of its training and inference runs helps identify inefficiencies early, such as underutilised processors or memory bottlenecks or I/O stalls, that translate directly into wasted computational resources and unnecessary energy consumption.
\end{enumerate}

\textit{Reporting.}
\begin{enumerate}[label=G\arabic*, ref=G\arabic*, resume=green]
    \item \label{si:G10} $\bigstar$\,Have I produced a model card or data card that includes energy consumption and carbon footprint, and documented the full computational cost of the project, including all experimental runs and not just the final training run? Reporting only the final model's cost systematically underestimates the true environmental footprint of the R\&D cycle. Extending the model card framework proposed by \citet{mitchell2019model} to include Green AI considerations supports transparency and enables the community to make informed decisions about model reuse and its associated environmental cost.
    \item \label{si:G11} Have I shared model weights, training code, and pre-processed datasets where possible, to avoid redundant retraining by other groups?
\end{enumerate}

\subsection*{Equitable and Fair}

\textit{Scoping.}
\begin{enumerate}[label=E\arabic*, ref=E\arabic*, series=eef]
    \item \label{si:E1} $\bigstar$\,Have all knowledge systems, including impacted communities and domain experts, been considered in the problem scoping? Does the project follow a collaborative model in which they share power and responsibility? \cite{mozaffari2026rise,mcgovern2022we} We suggest reporting how it was determined which communities are affected, which of them were included, and how.
\end{enumerate}

\textit{Data.}
\begin{enumerate}[label=E\arabic*, ref=E\arabic*, resume=eef]
    \item \label{si:E2} $\bigstar$\,Have I understood the data I will use as input, including how it was created and the biases it may carry? This includes reading Datasheets for Datasets \cite{connolly2025datasheets,gebru2021datasheets} and knowing whether the data come from observations, numerical models, or a combination of both.
    \item \label{si:E3} $\bigstar$\,Have I analysed how bias propagates through my model? Have I inspected the data quality, coverage, and accuracy, and traced how upstream biases (sensor placement, funding priorities, historical instrument changes) affect downstream predictions? If I find disparities, can I incorporate them into my design to reduce their impact? \cite{connolly2025datasheets,mcgovern2022we,mcgovern2024identifying} We suggest reporting which biases were considered and how they were addressed.
    \item \label{si:E4} Is the distribution of the data preserved across the training, validation, and test splits? Have I evaluated how my model performs on out-of-distribution inputs arising from non-stationarity, instrument changes, and distributional shifts after deployment? Have I tested edge cases and defined physical bounds on outputs? \cite{mcgovern2022we}
\end{enumerate}

\textit{Reporting.}
\begin{enumerate}[label=E\arabic*, ref=E\arabic*, resume=eef]
    \item \label{si:E5} Am I preparing a Model Card for my model, and does it clearly state the model's limitations and intended domain of application? \qref{G10} adds the energy and carbon information it should contain.
    \item \label{si:E6} If my model is open source, am I providing everything needed to replicate its training and evaluation? This includes training data, saved weights, parameters, activations, checkpoints, and environments (see also \qref{G11}). If the training data are not directly available, am I including the preprocessing steps needed to obtain them from an accessible source?
    \item \label{si:E7} If I am producing datasets, am I preparing Datasheets for Datasets? If they are to be open and reusable for other applications, am I following the FAIR principles? \cite{wilkinson2016fairprinciples}
    \item \label{si:E8} $\bigstar$\,If I used LLMs or VLMs in the course of my work, have I acknowledged their use? \citet{porsdam2024guidelines} discuss how to use LLMs ethically and give the following example of acknowledgement: \textit{``Any use of generative AI in this manuscript adheres to ethical guidelines for use and acknowledgement of generative AI in academic research. Each author has made a substantial contribution to the work, which has been thoroughly vetted for accuracy, and assumes responsibility for the integrity of their contributions.''} We further recommend disclosing which models and versions were used and for what purposes, so that readers can judge possible biases and distinguish between studies that rely on generative and agentic AI to different extents.
\end{enumerate}

\textit{Deployment.}
\begin{enumerate}[label=E\arabic*, ref=E\arabic*, resume=eef]
    \item \label{si:E9} $\bigstar$\,If the model is open source and open-weight, are the code and data actually accessible? Are they behind a paywall, or limited to a paid API? Does running the model require specific hardware, an HPC system, internet access, or other infrastructure?
    \item \label{si:E10} Could my model or its outputs be repurposed against global sustainable development? Examples include dual use, or accelerating harmful activities such as optimising fossil fuel extraction \cite{rolnick2022tackling}.
    \item \label{si:E11} $\bigstar$\,Could the deployment of my model distribute its benefits unfairly? Are any disadvantaged communities left out? \cite{mcgovern2022we}
\end{enumerate}

\subsection*{Trustworthy and Transparent}

\textit{Scoping.}
\begin{enumerate}[label=T\arabic*, ref=T\arabic*, series=trust]
    \item \label{si:T1} Have I identified the inductive biases my architecture encodes, and assessed whether physical knowledge can be embedded directly into the model? Adopting a data-driven approach means handing control of the modelling assumptions -- locality, recurrence, smoothness -- over to the architecture itself, and these assumptions are rarely neutral \cite{reichstein2025early, teney2025neuralredshiftrandomnetworks}. Neural networks tend to favour simple solutions, which can lead them to discard causally relevant structure in favour of simpler but causally irrelevant predictors; such shortcut behaviour has been documented in Earth-system settings \cite{mcgovern2022we, reichstein2025early}, and generic architectures may encode priors poorly matched to geophysical fields \cite{battaglia2018relationalinductivebiasesdeep, bonavita2024some}. In the Earth-system context, one established response is hybrid or knowledge-guided modelling, in which governing equations, conservation constraints, or known process relations are embedded in the learning process rather than left to be inferred \cite{reichstein2019deep, karpatne2022knowledge, karniadakis2021physics}. Constraints can be imposed architecturally or through the loss function, with architectural formulations able to enforce conservation laws to numerical precision \cite{beucler2021enforcing, willard2022integrating}. Such approaches can reduce non-physical and implausible behaviour and improve robustness and interpretability \cite{reichstein2025early, kashinath2021physics}, though the benefit is not automatic: constraint formulation and training remain non-trivial, and physical consistency alone does not guarantee forecast skill \cite{bonavita2024some}.

    \item \label{si:T2} $\bigstar$\,Have I established who is accountable when this model produces harm, and who has the authority to govern its data and outputs? Naming accountability as a principle (the ``A'' in FATES\footnote{The acronym has a layered history: the FAT/ML workshops paired fairness, accountability and transparency from 2014, the Microsoft Research FATE group added ethics, and Wing extended the set to FATES with an ``S'' for safety and security \cite{wing2018fates}. Earth-system work has since adopted the same acronym with sustainability in that slot \cite{reichstein2025early}, which is the sense used here and the one that maps onto the Green pillar of this checklist.}) is not the same as following it: the question only becomes operational once specific people, roles, or institutions can be named. Accountability and transparency also function differently from the other principles in these frameworks: they are end-to-end governing commitments, spanning the full design and implementation workflow, rather than properties of a finished model \cite{leslie2019understanding}. The CARE principles address the governance half, recognising that data-sovereign communities -- most notably Indigenous peoples and Global South partners -- should hold meaningful authority over how data describing them is collected, used, and shared \cite{carroll2020care, jennings2023applying}. In practice this means asking whether the people most affected by a model can request changes, audit its decisions, or trigger its retirement, and who answers for it when it causes harm \cite{stall2023ethical}. Where Earth-science work concerns lands and ecosystems whose stewards are not the modellers, CARE-style governance gives concrete content to a commitment that would otherwise remain aspirational.
\end{enumerate}

\textit{Training.}
\begin{enumerate}[label=T\arabic*, ref=T\arabic*, resume=trust]
    \item \label{si:T3} Where outputs are used to attribute causes or answer what-if questions, have I used causal discovery or causal inference techniques to identify the relationships between variables, rather than relying on correlation alone \cite{campsvalls2023causalfromdata, runge2023causalinferencetimeseries}? A model can be skilful and still produce counterfactuals that are not usable. It also compounds the simplicity bias raised in \qref{T1}, since networks that prefer simple solutions may discard causally relevant structure in favour of simpler predictors \cite{geirhos2020shortcut, reichstein2025early}.
\end{enumerate}

\textit{Eval.}
\begin{enumerate}[label=T\arabic*, ref=T\arabic*, resume=trust]
    \item \label{si:T4} $\bigstar$\,Have I made my model's outputs interpretable and its confidence quantifiable? A point prediction on its own tells a downstream user neither why the model produced it nor how much weight to place on it, and both are needed before a model can support a decision. On the first, consider interpretable model classes where feasible, or XAI methods applied to a complex model \cite{acquaviva2024ethics,dramsch2025xaifostertrust}; the ``black box'' framing is not a fixed property of data-driven models, and recent operational work shows learned weather models reproducing physically consistent linkages between atmospheric variables when compared against traditional adjoint sensitivity analyses \cite{rabier2026weather}. On the second, established techniques include ensembling, Bayesian deep learning, conformal prediction, calibrated classifiers, and post-hoc reliability diagrams \cite{abdar2021uqreview, gawlikowski2023uqsurvey}. Report both spatially and across the distribution rather than as global aggregates. Miscalibration in weather and climate tends to be regionally heterogeneous, so a model that is sharp over Europe and underconfident in the tropics presents its users with an asymmetric risk profile \cite{olivetti2025weather} -- an equity concern directly related to \qref{E11}. Global means also conceal compensating errors: one data-driven model showed a near-neutral global-mean temperature response under a warmer climate state only because cooling over land offset warming over the tropical ocean \cite{rackow2024robustness}, and cold biases in recent evaluations concentrate in the hottest predicted temperatures -- precisely the tail that drives impacts -- while the cold tail appears almost unbiased \cite{landsberg2026forecasting}.

    \item \label{si:T5} $\bigstar$\,Have I ruled out data leakage in my evaluation, and does my evaluation design actually test the conditions the model will face? Random $k$-fold cross-validation on spatially or temporally autocorrelated data systematically overstates skill, because nearby points end up in both the training and the test sets \cite{roberts2017crossvalidation}; a review of environmental ML studies found this principle violated often enough to produce a body of overly optimistic published results \cite{schultz2021candeep}. Use blocked spatial cross-validation, time-based holdouts, or leave-one-region-out splits as appropriate to the task, with block lengths well above the autocorrelation scale and repeated sampling to check that conclusions are not an artefact of one particular split \cite{schultz2021candeep}. Check also whether any preprocessing step (standardisation, imputation, target leakage from reanalysis assimilation) gives the model access to information it would not have at inference time \cite{kapoor2023leakage, kapoor2024reforms}. Holding out in time is not by itself sufficient if the held-out period still resembles the training period climatologically: models performing well on conventional benchmarks were found to carry systematic biases once evaluated over years displaced from their training climatology, and a trivial persistence baseline tracked the recent mean climate more faithfully than they did \cite{landsberg2026forecasting}. This question is the operational counterpart of \qref{E4}.
\end{enumerate}

\textit{Reporting.}
\begin{enumerate}[label=T\arabic*, ref=T\arabic*, resume=trust]
    \item \label{si:T6} $\bigstar$\,Have I disclosed key modelling choices -- architecture, hyperparameters, loss function, evaluation metrics -- and the reasoning behind them \cite{mcgovern2022we}? These choices constrain what a network can learn whether or not they are reported, and whether or not they were made deliberately \cite{schultz2021candeep}. This is the point \qref{T1} raises about inductive bias, seen from the reporting end -- disclosure does not add assumptions to a model, it makes visible the ones already shaping the result. Metric choice deserves explicit justification in particular, since it is coupled to the loss: data-driven forecasts have been shown to carry energy spectra departing markedly from both their training reanalysis and conventional numerical models, an over-smoothing that a headline error score will not reveal \cite{bonavita2024some}.
\end{enumerate}

\textit{Deployment.}
\begin{enumerate}[label=T\arabic*, ref=T\arabic*, resume=trust]
    \item \label{si:T7} Once the model is deployed or released, who monitors it for drift, and on what schedule? Climate is non-stationary by construction (\qref{E4}) -- the marginal distribution of inputs and the input-to-output relationship both move under climate change. Two mechanisms are worth planning for. The first is change upstream of the model: at ECMWF, an upgrade to the physics-based system supplying initial conditions moved the input distribution away from the training data, and the learned model required retuning alongside it to avoid degraded performance \cite{rabier2026weather}. The second is change in the system itself, which does not wait until after release: models evaluated on recent years reproduce temperatures resembling those of 15--20 years earlier \cite{landsberg2026forecasting}, and drift back towards their training climate when initialised from future states \cite{rackow2024robustness}. Plan, before release, for monitoring of input-distribution drift, a refresh cadence, criteria for retraining or retirement, and a clear notification path to downstream users when performance degrades \cite{gama2014drift, acquaviva2024ethics}.
\end{enumerate}

\clearpage
\section*{Supplementary Table 1: Self-Assessment Card}

The following card is designed as a practical companion to the checklist in Section~2 of the main text. For each question, mark one of four responses: \textit{Done}, \textit{Aware} (recognised but not yet addressed), \textit{No} (not considered), or \textit{N/A}. The \textit{Stage} column gives the earliest project phase at which each question should be raised (Scoping, Data, Training, Eval, Reporting, Deployment), as defined in Section~2 of the main text. A fillable version will be made available upon publication.

\newcommand{\cbox}{$\square$}

\begin{tcolorbox}[
  colback=gray!5!white,
  colframe=black!75,
  title=\textbf{Self-Assessment Card},
  breakable
]
\footnotesize
\renewcommand{\arraystretch}{1.30}
\setlength{\tabcolsep}{3pt}
\noindent\textbf{How to use:} For each question, tick one box.
$\bigstar$ = Core question (prioritise these). The \textit{Stage} column indicates the typical project phase at which each question is most actionable.\\[0.4em]
\begin{tabularx}{\linewidth}{@{} c X >{\centering\arraybackslash}p{1.3cm} >{\centering\arraybackslash}p{0.8cm}
  >{\centering\arraybackslash}p{0.75cm} >{\centering\arraybackslash}p{0.85cm}
  >{\centering\arraybackslash}p{0.6cm} >{\centering\arraybackslash}p{0.7cm} @{}}
\toprule
\textbf{ID} & \textbf{Question} & \textbf{Stage} & \textbf{Core}
  & \textcolor{green!55!black}{\textbf{Done}}
  & \textcolor{orange!80!black}{\textbf{Aware}}
  & \textcolor{red!60!black}{\textbf{No}}
  & \textbf{N/A} \\
\midrule
\multicolumn{8}{@{}l}
  {\textbf{\textcolor{green!50!black}{$\blacktriangleright$ Green}}}\\
\midrule
\qref{G1}  & Justify net carbon cost vs.\ benefit              & Scoping    &            & \cbox & \cbox & \cbox & \cbox \\
\qref{G2}  & Fine-tune rather than train from scratch        & Scoping    &            & \cbox & \cbox & \cbox & \cbox \\
\qref{G3}  & Feature selection and ablation                    & Data       & $\bigstar$ & \cbox & \cbox & \cbox & \cbox \\
\qref{G4}  & Check data granularity                            & Data       &            & \cbox & \cbox & \cbox & \cbox \\
\qref{G5}  & Track all experiments                             & Training   & $\bigstar$ & \cbox & \cbox & \cbox & \cbox \\
\qref{G6}  & Track carbon footprint and grid intensity         & Training   & $\bigstar$ & \cbox & \cbox & \cbox & \cbox \\
\qref{G7}  & Prune, distil, or train on a data subset          & Training   &            & \cbox & \cbox & \cbox & \cbox \\
\qref{G8}  & Tool-based hyperparameter optimisation            & Training   &            & \cbox & \cbox & \cbox & \cbox \\
\qref{G9}  & Profile pipeline scalability                      & Training   &            & \cbox & \cbox & \cbox & \cbox \\
\qref{G10} & Model/data card with full compute cost            & Reporting  & $\bigstar$ & \cbox & \cbox & \cbox & \cbox \\
\qref{G11} & Share weights, code, and data                     & Reporting  &            & \cbox & \cbox & \cbox & \cbox \\
\midrule
\multicolumn{8}{@{}l}
  {\textbf{\textcolor{blue!60!black}{$\blacktriangleright$ Equitable \& Fair}}}\\
\midrule
\qref{E1}  & Include all knowledge systems, affected communities & Scoping  & $\bigstar$ & \cbox & \cbox & \cbox & \cbox \\
\qref{E2}  & Know your data (datasheet, source, type)          & Data       & $\bigstar$ & \cbox & \cbox & \cbox & \cbox \\
\qref{E3}  & Bias propagation and data disparities             & Data       & $\bigstar$ & \cbox & \cbox & \cbox & \cbox \\
\qref{E4}  & Splits and distribution shifts                    & Data       &            & \cbox & \cbox & \cbox & \cbox \\
\qref{E5}  & Prepare a Model Card with limitations             & Reporting  &            & \cbox & \cbox & \cbox & \cbox \\
\qref{E6}  & Share everything needed to replicate              & Reporting  &            & \cbox & \cbox & \cbox & \cbox \\
\qref{E7}  & Datasheets for Datasets; FAIR principles          & Reporting  &            & \cbox & \cbox & \cbox & \cbox \\
\qref{E8}  & Acknowledge LLM/VLM use                           & Reporting  & $\bigstar$ & \cbox & \cbox & \cbox & \cbox \\
\qref{E9}  & Is open source truly accessible?                  & Deployment & $\bigstar$ & \cbox & \cbox & \cbox & \cbox \\
\qref{E10} & Assess dual-use and misuse risk                   & Deployment &            & \cbox & \cbox & \cbox & \cbox \\
\qref{E11} & Who benefits, who is excluded?                    & Deployment & $\bigstar$ & \cbox & \cbox & \cbox & \cbox \\
\midrule
\multicolumn{8}{@{}l}
  {\textbf{\textcolor{orange!70!black}{$\blacktriangleright$ Trustworthy \& Transparent}}}\\
\midrule
\qref{T1}  & Inductive bias; hybrid/physics-informed modelling & Scoping    &            & \cbox & \cbox & \cbox & \cbox \\
\qref{T2}  & Accountability and CARE governance                & Scoping    & $\bigstar$ & \cbox & \cbox & \cbox & \cbox \\
\qref{T3}  & Causal discovery/inference                        & Training   &            & \cbox & \cbox & \cbox & \cbox \\
\qref{T4}  & XAI and predictive uncertainty                    & Eval       & $\bigstar$ & \cbox & \cbox & \cbox & \cbox \\
\qref{T5}  & Rule out leakage; test on displaced regimes       & Eval       & $\bigstar$ & \cbox & \cbox & \cbox & \cbox \\
\qref{T6}  & Disclose key modelling choices                    & Reporting  & $\bigstar$ & \cbox & \cbox & \cbox & \cbox \\
\qref{T7}  & Plan post-deployment drift monitoring             & Deployment &            & \cbox & \cbox & \cbox & \cbox \\
\bottomrule
\end{tabularx}
\end{tcolorbox}

\clearpage

\section*{Supplementary Tables 2--5: Metrics}

Most checklist questions ask whether an issue has been considered. For some of them, a number can also show how well it has been addressed: how much carbon a project emitted (\qref{G6}), whether skill holds up in data-sparse regions (\qref{E11}), or whether an evaluation split leaks information (\qref{T5}). Supplementary Tables~2--5 list metrics that provide this kind of evidence. They serve two purposes: they help a team decide how to answer a question on the Self-Assessment Card (Supplementary Table~1), and they give concrete figures to report in model and data cards (\qref{G10}, \qref{E5}). The metrics were selected from a review of the literature on green, fair, and trustworthy ML and filtered for their relevance to Earth-system applications. They are neither exhaustive nor mandatory: which ones apply depends on the task, the data, and the model, and a project may need only a few of them.

\noindent\textbf{How to read the tables.} Each row links a metric to the checklist questions it helps answer (\textit{Checklist} column) and to the project stages at which it is computed or reported (\textit{Stages} column, where Sc = Scoping, Da = Data, Tr = Training, Ev = Eval, Re = Reporting, De = Deployment). The stage of a metric can differ from that of the question it supports: disaggregated skill scores, for instance, are computed during evaluation but inform \qref{E11}, which is raised at deployment. Questions about scoping decisions, documentation, sharing, and governance (e.g.\ \qref{E1}, \qref{E5}--\qref{E10}, \qref{T2}, \qref{T6}) are answered by reporting what was done rather than by a number, and have no associated metrics. Several metrics originally developed for fairness in social applications are adapted here by replacing demographic groups with geographic regions, climate zones, or event classes.

The distribution-shift metrics serve both \qref{E4}, when assessing the data splits before training, and \qref{T7}, when monitoring incoming data after deployment, and are therefore reported in a table of their own (Supplementary Table~4).

\begin{tcolorbox}[
  colback=gray!5!white,
  colframe=black!75,
  title=\textbf{Supplementary Table 2 \textbar{} Green AI Metrics}
]
\footnotesize
\renewcommand{\arraystretch}{1.15}
\setlength{\tabcolsep}{3pt}
\noindent Stages: Sc = Scoping, Da = Data, Tr = Training, Ev = Eval, Re = Reporting, De = Deployment.\\[0.4em]
\begin{tabularx}{\linewidth}{@{} >{\raggedright\arraybackslash}p{2.2cm} >{\raggedright\arraybackslash}X
  >{\centering\arraybackslash}p{1.38cm} >{\centering\arraybackslash}p{1.32cm}
  >{\raggedright\arraybackslash}p{1.55cm} @{}}
\toprule
\textbf{Metric} & \textbf{Description} & \textbf{Stages} & \textbf{Checklist} & \textbf{References} \\
\midrule
\multicolumn{5}{@{}l}{\textbf{\textcolor{green!50!black}{$\blacktriangleright$ Green}}}\\
\midrule
FLOPs & Hardware-agnostic count of floating-point operations per model output. & Sc$\cdot$\allowbreak{}Re & \qref{G1}, \qref{G7} & \cite{schwartz2020green,torned2023greenmlreview} \\
Energy consumption (kWh) & Total electricity drawn by GPU/CPU/RAM during a compute job. & Tr$\cdot$\allowbreak{}Ev$\cdot$\allowbreak{}De$\cdot$\allowbreak{}Re & \qref{G6}, \qref{G10} & \cite{strubell2019energy,lannelongue2021green,henderson2020systematic} \\
GPU-/CPU-hours & Processor count times wall-clock time. & Tr$\cdot$\allowbreak{}Ev$\cdot$\allowbreak{}De$\cdot$\allowbreak{}Re & \qref{G5}, \qref{G9}, \qref{G10} & \cite{strubell2019energy,henderson2020systematic} \\
TDP & Maximum sustained power draw specified by the manufacturer. & Tr$\cdot$\allowbreak{}Ev$\cdot$\allowbreak{}De$\cdot$\allowbreak{}Re & \qref{G6} & \cite{budenny2022eco2AI,lannelongue2023greener} \\
GPU utilisation (\%) & Fraction of GPU capacity actively used; low utilisation (30--60\% typical) means TDP-based estimates overstate efficiency. & Tr$\cdot$\allowbreak{}Ev$\cdot$\allowbreak{}De$\cdot$\allowbreak{}Re & \qref{G9} & \cite{henderson2020systematic,wu2022sustainableai} \\
CO$_2$eq & Energy consumption multiplied by grid carbon intensity. & Tr$\cdot$\allowbreak{}Ev$\cdot$\allowbreak{}De$\cdot$\allowbreak{}Re & \qref{G6}, \qref{G10} & \cite{lacoste2019carbonemissions,schwartz2020green,lannelongue2021green} \\
Grid carbon intensity & gCO$_2$eq per kWh from the local electricity grid. & Sc$\cdot$\allowbreak{}Tr$\cdot$\allowbreak{}Ev$\cdot$\allowbreak{}De$\cdot$\allowbreak{}Re & \qref{G6} & \cite{lacoste2019carbonemissions,henderson2020systematic,anthony2020carbontracker} \\
PUE & Ratio of total facility energy to IT equipment energy (global avg.\ $\sim$1.57). & Sc$\cdot$\allowbreak{}Tr$\cdot$\allowbreak{}Ev$\cdot$\allowbreak{}De$\cdot$\allowbreak{}Re & \qref{G6} & \cite{strubell2019energy,lannelongue2021green,lannelongue2023greener} \\
Embodied carbon & CO$_2$eq from hardware manufacturing amortised over server lifetime and proportioned to utilisation. & Tr$\cdot$\allowbreak{}Ev$\cdot$\allowbreak{}De$\cdot$\allowbreak{}Re & \qref{G6}, \qref{G10} & \cite{wu2022sustainableai,lannelongue2023greener} \\
Pragmatic Scaling Factor (PSF) & User-estimated multiplier applied to single-run emissions to account for debugging and hyperparameter sweeps across a project. & Re & \qref{G5}, \qref{G10} & \cite{lannelongue2021green,bannour2021carbonnlp} \\
Energy-to-accuracy ratio & kWh consumed per unit of accuracy/skill improvement. & Tr$\cdot$\allowbreak{}Ev$\cdot$\allowbreak{}De$\cdot$\allowbreak{}Re & \qref{G7} & \cite{peykani2026greenaireview,schwartz2020green} \\
Data storage footprint & Lifecycle CO$_2$eq of storing datasets ($\sim$10 kgCO$_2$e/TB/yr). & Sc$\cdot$\allowbreak{}Da$\cdot$\allowbreak{}Re & \qref{G4} & \cite{lannelongue2023greener} \\
\bottomrule
\end{tabularx}
\end{tcolorbox}

\begin{tcolorbox}[
  colback=gray!5!white,
  colframe=black!75,
  title=\textbf{Supplementary Table 3 \textbar{} Equitable \& Fair Metrics}
]
\footnotesize
\renewcommand{\arraystretch}{1.15}
\setlength{\tabcolsep}{3pt}
\noindent Stages: Sc = Scoping, Da = Data, Tr = Training, Ev = Eval, Re = Reporting, De = Deployment.\\[0.4em]
\begin{tabularx}{\linewidth}{@{} >{\raggedright\arraybackslash}p{2.2cm} >{\raggedright\arraybackslash}X
  >{\centering\arraybackslash}p{1.38cm} >{\centering\arraybackslash}p{1.32cm}
  >{\raggedright\arraybackslash}p{1.55cm} @{}}
\toprule
\textbf{Metric} & \textbf{Description} & \textbf{Stages} & \textbf{Checklist} & \textbf{References} \\
\midrule
\multicolumn{5}{@{}l}{\textbf{\textcolor{blue!60!black}{$\blacktriangleright$ Equitable \& Fair}}}\\
\midrule
Geographic diversity ($^{1}D_{\mathrm{geo}}$, KL divergence) & Effective number of places represented in the data and divergence from a reference spatial distribution. & Da$\cdot$\allowbreak{}Ev & \qref{E3} & \cite{liu2025geodiversity} \\
Observation coverage by region & Share of missing data and observing-network density per region. & Sc$\cdot$\allowbreak{}Da$\cdot$\allowbreak{}Re & \qref{E3}, \qref{E11} & \cite{kapoor2024reforms,mcgovern2022we} \\
Class imbalance ratio & Ratio of majority to minority samples (e.g.\ background states vs.\ extremes). & Da & \qref{E3} & \cite{lequy2022fairdatasets,mehrabi2021biassurvey} \\
Disaggregated skill and calibration & Skill and reliability scores reported per region, climate zone or season. & Ev$\cdot$\allowbreak{}De & \qref{E11}, \qref{T4} & \cite{weerts2023fairlearn,mitchell2021fairness} \\
ABROCA & Absolute area between the ROC curves of two groups (e.g.\ data-rich vs.\ data-sparse regions). & Ev & \qref{E11} & \cite{gardner2019abroca,lequy2022fairdatasets} \\
\bottomrule
\end{tabularx}
\end{tcolorbox}

\begin{tcolorbox}[
  colback=gray!5!white,
  colframe=black!75,
  title=\textbf{Supplementary Table 4 \textbar{} Distribution Shift Metrics}
]
\footnotesize
\renewcommand{\arraystretch}{1.15}
\setlength{\tabcolsep}{3pt}
\noindent Shared by \qref{E4} (computed before training on the data splits) and \qref{T7} (recomputed on incoming data after deployment). Stages: Sc = Scoping, Da = Data, Tr = Training, Ev = Eval, Re = Reporting, De = Deployment.\\[0.4em]
\begin{tabularx}{\linewidth}{@{} >{\raggedright\arraybackslash}p{2.2cm} >{\raggedright\arraybackslash}X
  >{\centering\arraybackslash}p{1.38cm} >{\centering\arraybackslash}p{1.32cm}
  >{\raggedright\arraybackslash}p{1.55cm} @{}}
\toprule
\textbf{Metric} & \textbf{Description} & \textbf{Stages} & \textbf{Checklist} & \textbf{References} \\
\midrule
\multicolumn{5}{@{}l}{\textbf{\textcolor{blue!60!black}{$\blacktriangleright$ Equitable \& Fair}} \textbf{/} \textbf{\textcolor{orange!70!black}{Trustworthy \& Transparent}}}\\
\midrule
Wasserstein distance & Minimum transport cost between two distributions (e.g.\ training vs.\ test or incoming data). & Da$\cdot$\allowbreak{}Ev$\cdot$\allowbreak{}De & \qref{E4}, \qref{T7} & \cite{vissio2020wasserstein} \\
Predictor-space distance & Distance of test or incoming samples from the nearest training samples in input space. & Da$\cdot$\allowbreak{}Ev$\cdot$\allowbreak{}De & \qref{E4}, \qref{T5}, \qref{T7} & \cite{roberts2017crossvalidation} \\
Climate lag & Years between the evaluation period and the past period whose climatology best matches the model output. & Ev$\cdot$\allowbreak{}De & \qref{E4}, \qref{T5}, \qref{T7} & \cite{landsberg2026forecasting} \\
OOD detection AUROC / FPR@95TPR & Ability of a detector to separate in-distribution from out-of-distribution states. & Ev$\cdot$\allowbreak{}De & \qref{E4}, \qref{T7} & \cite{humblot2023beyondauroc,yang2024oodsurvey} \\
\bottomrule
\end{tabularx}
\end{tcolorbox}

\begin{tcolorbox}[
  colback=gray!5!white,
  colframe=black!75,
  title=\textbf{Supplementary Table 5 \textbar{} Trustworthy \& Transparent Metrics}
]
\footnotesize
\renewcommand{\arraystretch}{1.15}
\setlength{\tabcolsep}{3pt}
\noindent Stages: Sc = Scoping, Da = Data, Tr = Training, Ev = Eval, Re = Reporting, De = Deployment.\\[0.4em]
\begin{tabularx}{\linewidth}{@{} >{\raggedright\arraybackslash}p{2.2cm} >{\raggedright\arraybackslash}X
  >{\centering\arraybackslash}p{1.38cm} >{\centering\arraybackslash}p{1.32cm}
  >{\raggedright\arraybackslash}p{1.55cm} @{}}
\toprule
\textbf{Metric} & \textbf{Description} & \textbf{Stages} & \textbf{Checklist} & \textbf{References} \\
\midrule
\multicolumn{5}{@{}l}{\textbf{\textcolor{orange!70!black}{$\blacktriangleright$ Trustworthy \& Transparent}}}\\
\midrule
\multicolumn{5}{@{}l}{\textit{Inductive bias and physical consistency}}\\
Physical-constraint violation & Residual of conservation laws and fraction of outputs breaking physical bounds. & Tr$\cdot$\allowbreak{}Ev$\cdot$\allowbreak{}Re & \qref{T1}, \qref{E4} & \cite{beucler2021enforcing,kashinath2021physics} \\
Long-rollout stability & Skill decay and drift of the mean state over long autoregressive runs. & Ev$\cdot$\allowbreak{}De & \qref{T1}, \qref{E4} & \cite{kashinath2021physics,chattopadhyay2020spatial} \\
\midrule
\multicolumn{5}{@{}l}{\textit{Causality}}\\
Causal-discovery accuracy & False-positive rate and detection power of recovered causal links on synthetic benchmarks. & Tr$\cdot$\allowbreak{}Ev & \qref{T3} & \cite{runge2019detecting,runge2023causalinferencetimeseries,campsvalls2023causalfromdata} \\
Causal-network similarity & F1 score between causal networks of model output and observations. & Ev & \qref{T3}, \qref{T1} & \cite{nowack2020causal,campsvalls2023causalfromdata} \\
\midrule
\multicolumn{5}{@{}l}{\textit{Uncertainty, interpretability and spatially resolved evaluation}}\\
CRPS / spread--skill ratio & Proper score for probabilistic forecasts; ratio of ensemble-mean RMSE to ensemble spread. & Ev$\cdot$\allowbreak{}De & \qref{T4} & \cite{gneiting2007proper} \\
ENCE and reliability diagram & Normalised gap between predicted spread and RMSE across uncertainty bins. & Ev$\cdot$\allowbreak{}De & \qref{T4} & \cite{levi2022regressioncalib} \\
Brier score & Mean squared error of probability forecasts for binary events. & Ev$\cdot$\allowbreak{}De & \qref{T4} & \cite{brier1950verification,wang2025calibration} \\
Stratified bias (regional and tail) & Bias mapped per grid point and computed for the distribution tails. & Ev$\cdot$\allowbreak{}Re & \qref{T4}, \qref{T5}, \qref{E4} & \cite{landsberg2026forecasting} \\
Power spectrum and effective resolution & Spectral energy against wavenumber compared with reanalysis; reveals over-smoothing. & Ev$\cdot$\allowbreak{}Re & \qref{T4}, \qref{T1} & \cite{bonavita2024some,kashinath2021physics} \\
Attribution faithfulness and sensitivity & Agreement of attributions with output changes and their stability under input perturbations. & Ev & \qref{T4} & \cite{bhatt2020evaluating} \\
\midrule
\multicolumn{5}{@{}l}{\textit{Leakage and evaluation design}}\\
Cross-validation optimism gap & Skill difference between random and spatially/temporally blocked data splits. & Ev$\cdot$\allowbreak{}Re & \qref{T5} & \cite{roberts2017crossvalidation,schultz2021candeep,kapoor2023leakage} \\
Autocorrelation range and block length & Decorrelation length of the data, setting the minimum block size of the splits. & Da$\cdot$\allowbreak{}Ev$\cdot$\allowbreak{}Re & \qref{T5} & \cite{roberts2017crossvalidation,schultz2021candeep} \\
Skill vs.\ simple baseline & Skill gain over persistence, climatology or a linear model, with confidence interval. & Ev$\cdot$\allowbreak{}Re & \qref{T5}, \qref{T4} & \cite{kapoor2023leakage,kapoor2024reforms,landsberg2026forecasting} \\
\bottomrule
\end{tabularx}
\end{tcolorbox}

\clearpage
\section*{Supplementary Tables 6 and 7: Applying the checklist to our own work}

To show that the checklist is usable in ordinary research rather than merely aspirational, we applied the scoring system developed alongside the checklist to two of our own published studies: \textbf{Study A}, \citet{dainelli2026synthetic}, which generates synthetic extratropical cyclone fields with a generative adversarial network (GAN), and \textbf{Study B}, \citet{Palma2026-fy}, which trains a conditional variational autoencoder (cVAE) based on transformers for global seasonal forecasting. For each study we scored the 14 core questions of the checklist on a 0--2 scale, marking a question \textit{N/A} where it does not apply to the project. Below we give the scoring system and the score matrix for the two studies.

\renewcommand{\tablename}{Supplementary Table}
\setcounter{table}{5}

\begin{table}[h!]
\centering
\caption{Scoring system for the 14 core checklist questions and the compact descriptor for each scoring level. The levels are: \textbf{0} = not addressed, \textbf{1} = poorly addressed, \textbf{2} = well addressed, and \textit{N/A} = not applicable to the project.}

\label{tab:rubric}
\footnotesize
\renewcommand{\arraystretch}{1.30}
\setlength{\tabcolsep}{4pt}%
\begin{tabularx}{\textwidth}{@{} l X >{\raggedright\arraybackslash}p{2.1cm} >{\raggedright\arraybackslash}p{2.1cm} >{\raggedright\arraybackslash}p{2.1cm} >{\centering\arraybackslash}p{1.1cm} @{}}
\toprule
\textbf{ID} & \textbf{Core question} & \textbf{0 -- not addressed} & \textbf{1 -- poorly addressed} & \textbf{2 -- well addressed} & \textbf{N/A} \\
\midrule
\multicolumn{6}{@{}l}{\textbf{\textcolor{green!50!black}{$\blacktriangleright$ Green}}}\\
\midrule
\qref{G3}  & Need only the strongest-signal features (selection \& ablation) & No feature reduction considered & Only selection, or only ablation & Both selection and ablation & -- \\
\qref{G5}  & Keep track of all experiments & No tracking & Tracks only finished runs & Tracks every run, linked to code & -- \\
\qref{G6}  & Track training carbon footprint + computing location & Nothing measured & CO$_2$ tracked, no location & CO$_2$ + grid/location accounted & -- \\
\qref{G10} & Model/data card + full compute cost & No energy/carbon in any card & Final run documented only & All runs documented (incl.\ failed) & -- \\
\midrule
\multicolumn{6}{@{}l}{\textbf{\textcolor{blue!60!black}{$\blacktriangleright$ Equitable \& Fair}}}\\
\midrule
\qref{E1}  & All knowledge systems / impacted communities in scoping, sharing power & No involvement & Involved only at problem definition & Involved end-to-end & No affected communities \\
\qref{E2}  & Understood the input data (datasheets, origin, type, biases) & No research (blind trust) & Researched, no bias/limitation check & Researched + documented; judged on data & -- \\
\qref{E3}  & Inspected data bias, traced upstream to downstream & No research & Data bias only, no downstream & Upstream and downstream bias & -- \\
\qref{E8}  & Acknowledged LLM/VLM use, and its role and extent & Used but not acknowledged & Generic note; no tools / tasks / extent & Tools, tasks, extent named & None used \\
\qref{E9}  & Open-source: code + data truly accessible to anyone & Model and code unavailable & Only weights, or only code & Code, weights and data available & Not open-source \\
\qref{E11} & Unfair benefit distribution? Communities left out? & Unfair, not considered & Unfair, acknowledged + reported & No unfair distribution & Not deployed \\ 
\midrule
\multicolumn{6}{@{}l}{\textbf{\textcolor{orange!70!black}{$\blacktriangleright$ Trustworthy \& Transparent}}}\\
\midrule
\qref{T2}  & Accountability for harm + governance authority named & Not established & Accountable party named, no authority & Both established & -- \\
\qref{T4}  & Outputs interpretable + confidence quantifiable & Neither & Only one of the two & Both & -- \\
\qref{T5}  & Ruled out data leakage; evaluation tests real conditions & No leakage check & Leakage ruled out, weak eval design & Both & -- \\
\qref{T6}  & Disclosed modelling choices + reasoning & Not disclosed & Choices disclosed, no reasoning & Choices + reasoning & -- \\
\bottomrule
\end{tabularx}
\end{table}

\noindent\textbf{How the scores are combined.} Let $A$ be the set of applicable core questions for a study (those not marked \textit{N/A}), and let $s_q \in \{0,1,2\}$ be the score of question $q \in A$. The overall score is
\begin{equation}
  S_{\mathrm{overall}} \;=\; 10 \times
  \frac{\sum_{q\in A} s_q \;+\; b}{2\,|A| \;+\; 1},
\end{equation}
where $b = 1$ if no applicable question scores 0 and $b = 0$ otherwise (the flat bonus); the denominator always includes the potential bonus point. With no \textit{N/A}, the maximum attainable numerator is 29 (14$\times$2 $+$ 1), which maps to an overall score of 10; each \textit{N/A} question reduces the denominator by 2. We report the overall score for each study; there is no pass/fail threshold.


\begin{table}[h!]
\centering
\caption{Score matrix for the two studies.}

\label{tab:matrix}
\footnotesize
\renewcommand{\arraystretch}{1.25}
\begin{tabularx}{\textwidth}{@{} >{\raggedright\arraybackslash}X >{\centering\arraybackslash}p{1.8cm} >{\centering\arraybackslash}p{1.8cm} @{}}
\toprule
\textbf{ID - Core question} & \textbf{Study A} & \textbf{Study B} \\
\midrule
\multicolumn{3}{@{}l}{\textbf{\textcolor{green!50!black}{$\blacktriangleright$ Green}}}\\
\midrule
\textbf{G3} - Feature selection \& ablation       & 1 & 1 \\
\textbf{G5} - Track all experiments               & 0 & 1 \\
\textbf{G6} - Carbon footprint + location         & 0 & 0 \\
\textbf{G10} - Model/data card + full compute cost & 0 & 0 \\
\midrule
\multicolumn{3}{@{}l}{\textbf{\textcolor{blue!60!black}{$\blacktriangleright$ Equitable \& Fair}}}\\
\midrule
\textbf{E1} - Knowledge systems in scoping        & N/A & N/A \\
\textbf{E2} - Researched the data                 & 1 & 2 \\
\textbf{E3} - Bias propagation                    & 1 & 1 \\
\textbf{E8} - Acknowledge LLM/VLM use                         & 1 & 0 \\
\textbf{E9} - Open-source accessibility           & 2 & 1 \\
\textbf{E11} - Benefit distribution               & N/A & N/A \\
\midrule
\multicolumn{3}{@{}l}{\textbf{\textcolor{orange!70!black}{$\blacktriangleright$ Trustworthy \& Transparent}}}\\
\midrule
\textbf{T2} - Accountability \& governance        & 0 & 0 \\
\textbf{T4} - Interpretability + confidence       & 0 & 1 \\
\textbf{T5} - Leakage \& evaluation design        & 1 & 2 \\
\textbf{T6} - Disclose modelling choices          & 2 & 2 \\
\midrule
\textbf{Overall (0--10)}                          & 3.6 & 4.4 \\
\bottomrule
\end{tabularx}
\end{table}

\noindent\textbf{Score computation for Study A.} Two questions (\qref{E1} and \qref{E11}) are marked \textit{N/A}, leaving $|A| = 12$ applicable core questions whose scores sum to $\sum_{q\in A} s_q = 9$. Five applicable questions (\qref{G5}, \qref{G6}, \qref{G10}, \qref{T2}, \qref{T4}) score 0, so the flat bonus is $b = 0$. The overall score is therefore
\begin{equation}
  S_{\mathrm{overall}} \;=\; 10 \times \frac{9 + 0}{2 \times 12 + 1}
  \;=\; 10 \times \frac{9}{25} \;=\; 3.6,
\end{equation}
on the 0--10 scale.

\noindent\textbf{Score computation for Study B.} Two questions (\qref{E1} and \qref{E11}) are marked \textit{N/A}, leaving $|A| = 12$ applicable core questions whose scores sum to $\sum_{q\in A} s_q = 11$. Four applicable questions (\qref{G6}, \qref{G10}, \qref{E8}, \qref{T2}) score 0, so the flat bonus is $b = 0$. The overall score is therefore
\begin{equation}
  S_{\mathrm{overall}} \;=\; 10 \times \frac{11 + 0}{2 \times 12 + 1}
  \;=\; 10 \times \frac{11}{25} \;=\; 4.4,
\end{equation}
on the 0--10 scale.

\clearpage
\bibliography{sn-bibliography}